\documentclass[12pt]{article}
\usepackage{amsmath,amssymb}
 \usepackage{graphicx}

\usepackage{graphicx}
\usepackage{wrapfig}
\usepackage{color}
\usepackage{subcaption}

\usepackage{hyperref}
\usepackage[sort,compress]{cite}

\def\beq{\begin{eqnarray}}
\def\eeq{\end{eqnarray}}

\def\lb{\label}

\newcommand{\be}{\begin{equation}}
\newcommand{\ee}{\end{equation}}
\newcommand{\bea}{\begin{eqnarray}}
\newcommand{\eea}{\end{eqnarray}}
\newcommand{\bg}{\begin{gather}}

\newcommand{\bseq}{\begin{subequations}}
\newcommand{\eseq}{\end{subequations}}

\renewcommand{\ln}{\mathop{\rm ln}\nolimits}

\def\be{\begin{eqnarray}}
\def\ee{\end{eqnarray}}
\def\lb{\label}

\begin{document}

\title{{
Glowing Shadows of Deformed Kerr-like Wormholes }}
\vspace{0.9cm}
\author{ \text{ Sergey N. Solodukhin and Vagif Tagiev}} 

\date{}
\maketitle
\begin{center}
    \emph{Institut Denis Poisson UMR 7013,
  Universit\'e de Tours,}\\
  \emph{Parc de Grandmont, 37200 Tours, France} \\
\end{center}




\vspace{0.2mm}

\begin{abstract}
\noindent{ 
We investigate the influence of metric deformations that break geodesic separability on the shadows of Kerr black holes and their wormhole mimickers. While the deformed Kerr black hole retains a dark interior and a slightly distorted boundary, the deformed Kerr-like wormhole exhibits a rich internal structure of nested luminous rings and filaments within an otherwise dark shadow. These features arise from null geodesics that penetrate the wormhole, reach a turning point, and subsequently return to their original asymptotic region, producing distinctive lensing patterns. We identify signatures of chaotic dynamics in these structures and demonstrate the existence of chaotic trajectories using Poincaré sections. The luminous structures evolve over time: after an initially dark phase, corresponding to the time required for geodesics to reach a turning point on the wormhole-throat side and return, nested rings gradually emerge and expand. The predicted luminous structures provide a distinctive signature of the wormhole geometry that could be searched for in future observations with the Event Horizon Telescope.


}
\end{abstract}


\rule{7.7 cm}{.5 pt}\\
\noindent ~~~ {\footnotesize   vagif.tagiev@lmpt.univ-tours.fr \ \ sergey.solodukhin@lmpt.univ-tours.fr}

\newpage

\section{Introduction}
Observational evidence for black holes has accumulated through three independent channels: stellar-dynamical measurements, gravitational-wave observations, and imaging by the Event Horizon Telescope (EHT) \cite{Genzel:2024vou}. Nevertheless, these observations do not entirely rule out the possibility that the massive compact objects identified through these methods are instead horizonless objects that closely mimic the observational signatures of black holes. 
This possibility motivates the study of potentially observable features that could distinguish black holes from their horizonless mimickers.

An example of such a mimicker is the wormhole model introduced in \cite{Damour:2007ap}, in which the black-hole horizon is effectively replaced by a very long throat connecting two copies of asymptotically Minkowski spacetime. A more general class of such wormholes, including asymmetric configurations, was introduced in \cite{Solodukhin:2025opw}. A characteristic feature of the wormhole spacetime considered in \cite{Damour:2007ap} is the presence of two maxima of the radial potential, symmetrically located on opposite sides of the throat. The presence of the second maximum, on the other side of the throat,  strongly influences geodesic motion and can give rise to potentially observable phenomena that distinguish the wormhole geometry from a genuine black hole. One particularly striking example is the gravitational-wave echo effect \cite{Cardoso:2016rao}. A rotating wormhole geometry mimicking the Kerr black hole was subsequently introduced in \cite{Bueno:2017hyj}. In a more general context, rotating wormholes have been studied in previous works \cite{Teo:1998dp}, \cite{Clement:2022pjr}, \cite{Volkov:2026rpu}.

In the examples discussed above, both static and stationary, the spacetime possesses the complete set of symmetries required for the separation of variables in the geodesic equations, rendering the geodesic motion completely integrable. However, generic deformations of the metric that break separability are inevitably generated by the backreaction of classical and quantum matter.
This motivates us, in the present paper, to investigate the role of such deformations in observational signatures and to consider a more general class of metrics that do not admit separability. Specifically, we construct these metrics by introducing deformations of axisymmetric spacetimes that break the separability of the geodesic equations. To isolate the effects of these deformations on horizonless wormhole geometries and distinguish them from those arising in spacetimes with an event horizon, we consider deformations of both the Kerr black-hole metric and the Kerr-like wormhole metric introduced in \cite{Bueno:2017hyj}.
In the Kerr black hole case, the metric deformations considered here preserve the existence and regularity of the event horizon while modifying the geometry of the exterior region. We do not specify the physical mechanism responsible for these deformations; instead, we focus on their potential observational consequences.

Our primary interest is in how the breakdown of null-geodesic separability affects shadow morphology. 
We find that the shadow responds very differently in the black-hole and wormhole cases.
For the deformed Kerr black hole, the shadow remains completely dark, with only a slight modification of its boundary. By contrast, the shadow of the deformed Kerr-like wormhole develops intricate nested luminous ring-like features within an otherwise dark interior. These features are produced by null geodesics that penetrate the wormhole interior, reach a turning point, and subsequently escape to infinity. We further identify signatures of chaotic dynamics in the geodesic motion and investigate them using Poincaré sections.

Previous work on observational signatures of non-separable motion of geodesics includes \cite{Cunha:2015yba},  \cite{Heidmann:2022ehn},\cite{Gyulchev:2024iel}.

 
 \bigskip

\section{Metric deformations and the breakdown of geodesic  separability}

We use the Boyer–Lindquist coordinates $(t,r,\theta,\phi)$ in which the general metric that we consider in this paper takes the form:
\begin{equation}
\begin{aligned}
\text{d}s^2 ={}&
-\frac{Q}{\Sigma}
\left(\text{d}t-a\sin^2\theta\,\text{d}\phi\right)^2
+\frac{\sin^2\theta}{\Sigma}
\left[(r^2+a^2)\text{d}\phi-a\,\text{d}t\right]^2
+\frac{\Sigma}{\Delta}\,\text{d}r^2
+\Sigma\,\text{d}\theta^2\, .
\end{aligned}
\lb{1}
\end{equation}
We use following notations
\begin{equation}
\Sigma(r,\theta)=r^2+a^2\cos^2\theta,
\qquad
\Delta(r)=r^2-2M_0r+a^2,
\qquad Q(r,\theta)=r^2-2rM(r,\theta)+a^2\, , 
\lb{2}
\end{equation}
where we have introduced the function $M(r,\theta)$.  Thus, the allowed deviations from the Kerr metric are present in the mass function in the $(t,\phi)$ part of the metric.
This metric has the same symmetries and the corresponding Killing vectors, $\partial_t$ and $\partial_\phi$,  as the Kerr metric.
We also assume the symmetry $\theta\rightarrow \pi-\theta$ with respect to the equatorial plane. 
The function $\Delta(r)=0$ for $r=r_+$ so that $\Delta(r)>0$ for $r>r_+$. We assume that, similarly, $Q(r, \theta)>0$ for $r>r_+$. In the following analysis we 
focus on the region $r>r_+$. In the case of a black hole this is the region outside the horizon while in the case of a wormhole this is the entire spacetime.
In the case when $M(r,\theta)$ depends on the angle $\theta$ the geodesic equations do not admit the separation of variables as we now show.

The   Hamilton–Jacobi equation  for a null geodesic 
\be
g^{\mu\nu}\partial_\mu W\partial_\nu W=0
\lb{3}
\ee
in the metric \eqref{1} reduces to an equation in terms of  the variables $(r, \theta)$, after rescaling by $\Sigma$
\be
    \Delta(r)\left(\dfrac{\partial W}{\partial r}\right)^2+\left(\dfrac{\partial W}{\partial \theta}\right)^2 +V_{\text{eff}}(r, \theta)=0\, ,
    \lb{W}
 \ee
 \be   
V_{\text{eff}}(r, \theta)=    -\dfrac{1}{Q(r, \theta)}\left[E(r^2+a^2)-aL_z\right]^2+\left[aE\sin\theta -\dfrac{L_z}{\sin\theta}\right]^2\, ,
    \lb{V}
\ee
where $E$ and $L_z$ are respectively conserved energy and angular momentum of the particle. Below we put $E=1$.
We introduce a new radial coordinate 
\be
\rho=\int^r \frac{\text{d}r}{\sqrt{\Delta(r)}}\, , \  \  r(\rho)=M_0+\sqrt{M_0^2-a^2}\cosh \rho\, .
\lb{rho}
\ee
In terms of $(\rho, \theta)$, the equation (\ref{W}) can be written as 
\begin{equation}
    \left(\dfrac{\partial W}{\partial \rho}\right)^2+\left(\dfrac{\partial W}{\partial \theta}\right)^2+V_{\text{eff}}(\rho, \theta)=0\, .
    \label{HJeqflat}
\end{equation}
It describes the Hamiltonian evolution   in a two-dimensional flat space with the metric $\gamma_{ij}$,
\begin{equation}
    \text{d}s^2=\text{d}\rho^2+\text{d}\theta^2
    \label{HJmetric}
\end{equation}
with the Hamiltonian 
\begin{equation}
    H(q, p)=\dfrac{1}{2}\gamma^{ij}p_{i}p_{j}+\frac{1}{2}V_{\text{eff}}(q),
    \lb{H}
\end{equation}
where the generalized coordinates are $q=(\rho,\theta)$ and the corresponding momenta are $p=(p_\rho,p_\theta)$. The effective potential (\ref{V}) can be decomposed into three parts,
\begin{equation}
    \begin{aligned}
        V_{\text{eff}}(\rho, \theta, L_z)
        &=\underbrace{\left[a^2\sin^2\theta-\dfrac{\left(r^2(\rho)+a^2\right)^2}{Q}\right]}_{V_{0}}+L^2_z\underbrace{\left[\dfrac{1}{\sin^2\theta}-\dfrac{a^2}{Q}\right]}_{V_{2}}+2aL_z\underbrace{\left[\dfrac{r^2(\rho)+a^2}{Q}-1\right]}_{V_{1}}
    \end{aligned}
    \label{HJeffpot}
\end{equation}
To analyze the separability of this Hamiltonian, we use the standard criterion for orthogonal separation of the Hamilton-Jacobi equation as outlined in 
\cite{Benenti1997}, \cite{Waterloo}.

\vspace{0.2cm}
\noindent\textbf{Theorem (Benenti 1997). }\textit{A Hamiltonian}
\begin{equation}
    H(q, p)=\dfrac{1}{2}g^{ij}p_{i}p_{j}+V(q)
\end{equation}
\textit{is locally orthogonally separable if and only if there exists a characteristic rank-two Killing tensor $K^{ij}$, i.e. a Killing tensor satisfying}
\begin{equation}
    \nabla_{(i}K_{jk)}=0,
    \label{KillingTensoreq}
\end{equation}
\textit{with simple eigenvalues and orthogonally integrable eigenvectors, such that the potential satisfies the Bertrand-Darboux compatibility condition}
\begin{equation}
    \text{d}\left(K\text{d}V\right)=0\, .
    \label{BDequation}
\end{equation}
\vspace{0.2cm}
For the two-dimensional flat metric \eqref{HJmetric}, the general solution of the Killing tensor equation \eqref{KillingTensoreq} takes the form
\begin{equation}
    K=
    \begin{pmatrix}
        \alpha\theta^2+2\beta\theta+\gamma & -\alpha\rho\theta-\beta\rho-\delta\theta-\epsilon \\
        -\alpha\rho\theta-\beta\rho-\delta\theta-\epsilon & \alpha\rho^2+2\delta\rho+\zeta
    \end{pmatrix},
    \label{KillingGeneralHJ}
\end{equation}
where $(\alpha, \beta, \gamma, \delta, \epsilon, \zeta)$ are arbitrary constants.
Since the full compatibility condition (\ref{BDequation}) must hold for arbitrary values of $L_z$, it should be valid for each potential $V_0, V_1, V_2$ separately,
\begin{equation}
    \text{d}\left(K\text{d}V_{2}\right)=0,\quad \text{d}\left(K\text{d}V_{1}\right)=0,\quad \text{d}\left(K\text{d}V_{0}\right)=0.
\end{equation}
These equations can then be rewritten as the following system. 
\begin{equation}
    \begin{cases}
        a^2\text{d}\left(K\text{d}\sin^2\theta\right)-\text{d}\left(K\text{d}\dfrac{\left(r^2(\rho)+a^2\right)^2}{Q(\rho,\theta)}\right)=0
        \\[11pt]
        \text{d}\left(K\text{d}\dfrac{1}{\sin^2\theta}\right)-a^2\text{d}\left(K\text{d}\dfrac{1}{Q(\rho,\theta)}\right)=0
        \\[11pt]
        \text{d}\left(K\text{d}\dfrac{r^2(\rho)+a^2}{Q(\rho,\theta)}\right)=0
    \end{cases}
    \label{system}
\end{equation}
The analysis presented in Appendix \ref{app:nonseparability} demonstrates  that these equations imply that all the coefficients $\alpha=\beta=\delta=\epsilon=0$ must vanish. Therefore, the Killing tensor takes a constant diagonal form
\begin{equation}
    K=
    \begin{pmatrix}
        \gamma & 0 \\
        0 & \zeta
    \end{pmatrix}.
\end{equation}
Using this form of the Killing tensor, the second and third equations of the system \eqref{system} yield
\begin{equation}
(\gamma-\zeta)\partial_{\rho}\partial_{\theta}
\frac{1}{Q(\rho,\theta)}=0,
\qquad
(\gamma-\zeta)\partial_{\rho}\partial_{\theta}
\frac{r^2(\rho)+a^2}{Q(\rho,\theta)}=0.
\end{equation}
For a nontrivial Killing tensor, we must have \(\gamma\neq\zeta\). Combining the two conditions, and using
$
\frac{\text{d}}{\text{d}\rho}(r^2+a^2)=2r\sqrt{\Delta}\neq0
$
in the exterior region, we obtain
$
\partial_\theta\frac{1}{Q(\rho,\theta)}=0,
$
which is equivalent to
\begin{equation}
\partial_\theta Q(r,\theta)=0.
\end{equation}
Thus, a necessary condition for orthogonal separability of the Hamilton--Jacobi equation is that $Q$ depends only on the radial coordinate. In terms of the mass function introduced in \eqref{2}, this condition becomes
\begin{equation}
\partial_\theta M(r,\theta)=0.
\end{equation}
Therefore, within the class of metrics considered here, a generic angular dependence of the mass function breaks the orthogonal separability of the null geodesic equations and eliminates the additional quadratic integral of motion associated with the Carter constant \cite{Carter:1968rr}. We emphasize that this result does not exclude the possible existence of additional integrals of motion of higher order in the momenta.
In what follows, we consider metric deformations for which $M(r,\theta)$ has a nontrivial angular dependence.

\bigskip

\section{ Deformations of the Kerr metric, null geodesics and the shadows}

In the case of the Kerr metric, we want the deformation to preserve the event horizon of the original Kerr spacetime while introducing non-separable modifications of the geometry. There are two complementary characterizations of the horizon that we need to consider.

 There are two notions of horizon that could be used. 
 First, the horizon can be characterized as a null hypersurface defined by
 $f(r,\theta)=r-r_H(\theta)=0$ which satisfies $g^{\mu\nu}\partial_\mu f\partial_\nu f=0$. For the metric \eqref{1}, this gives the condition
$\Delta(r_H)+(\frac{\text{d}r_H}{\text{d}\theta})^2=0$. In particular, for a horizon located at a constant radius, $r_H={\rm const}$,  we obtain $\Delta(r_H)=0\Rightarrow r_H=r_+$. 
The outer solution is therefore
$
r_+=M_0+\sqrt{M_0^2-a^2},
$
which coincides with the Kerr horizon.

On the other hand, for a stationary and axisymmetric spacetime, a regular Killing horizon is generated by the Killing vector $\chi=\partial_t+\Omega_H\partial_\phi$  which becomes null on the horizon: $g_{\mu\nu}\chi^\mu \chi^\nu=g_{tt}+2\Omega_Hg_{t\phi}+ \Omega^2_Hg_{\phi\phi}=0$. Eliminating $\Omega_H$ we obtain the condition  $g_{t\phi}^2-g_{tt}g_{\phi\phi}=0$. For the metric \eqref{1} this gives $g_{t\phi}^2-g_{tt}g_{\phi\phi}=Q\sin^2\theta=0$, and  hence the Killing-horizon condition $Q(r_H, \theta)=0$. We note that this construction  also preserves the Kerr angular velocity of the horizon, $\Omega_H=\frac{a}{r_+^2+a^2}$.

In order for these two characterizations to identify the same horizon, we require both functions to vanish for the same value of $r$, 
$\Delta(r_+)=0$ and $Q(r_+, \theta)=0$. At the same time, we want to allow for nontrivial angular dependence of the metric functions, which breaks the separability of the geodesic equations. A convenient choice satisfying these requirements is
\be
M(r,\theta)=M_0(1-\Delta^2(r) F(r,\theta))\, , \ \ Q(r,\theta)=\Delta(r)[1+2M_0rF(r,\theta)\Delta(r)]\, .
\lb{21}
\ee
In particular, $\partial_\theta M(r, \theta)=-M_0\Delta^2(r)\partial_\theta F(r,\theta)$. 
The quadratic dependence on $\Delta$ ensures that the deformation vanishes sufficiently rapidly at the horizon. In particular, it guarantees that the metric components remain finite in horizon-penetrating coordinates, provided that $F(r,\theta)$ is sufficiently smooth.
The condition $\partial_\theta M(r, \theta)\sim \Delta^2(r)$ is needed for the absence of a curvature singularity at the horizon.
For the function $F(r,\theta)$ we adopt the following specific choice: 
 \be
 F(r,\theta)=\frac{\beta_1 a^2 \sin^2\theta}{r^6}\, ,
\lb{21}
\ee
where $\beta_1$ is a dimensionless deformation  parameter.  For $\beta_1>0$ we have that $Q(r,\theta)>0$  in the exterior region $r>r_+$. 
With this choice, the deformation decays sufficiently rapidly at spatial infinity and vanishes when rotation is absent, $a=0$.

Finally, requiring $M(r,\theta)>0$ (which means that the geometry does not admit closed timelike curves) in the exterior region $r>r_+$ imposes a restriction on the deformation parameter. For positive $\beta_1$, this condition reads
\begin{equation}
\beta_1<
\min_{r>r_+}
\frac{r^6}{a^2\Delta(r)^2}\, .
\label{23}
\end{equation}
The minimum can be evaluated explicitly as a function of the dimensionless spin parameter $a/M_0$. One finds that at the minimum $a=M_0$  
and $\beta_1<\frac{729}{16}\simeq 45.56$. 

In the Hamiltonian formulation, geodesic motion is described in terms of two pairs of canonical variables, $(p_\rho,\rho)$ and $(p_\theta,\theta)$, with the Hamiltonian given by (\ref{H}). The null geodesics, which are the focus of our study, satisfy the condition $H=0$. Since the kinetic part of the Hamiltonian is non-negative, the potential part must be non-positive. This condition defines a region in the coordinate space $(\rho,\theta)$ that we refer to as the {\it allowed region}; its complement, where the effective potential is positive, $V_{\text{eff}}(\rho,\theta)>0$, constitutes the {\it forbidden region}.
On the boundary of the forbidden region, where $V_{\text{eff}}(\rho,\theta)=0$, both momenta vanish, $p_\rho=p_\theta=0$. These points correspond to turning points of the null geodesics. We note that, in the Kerr metric, the existence of the Carter  constant \cite{Carter:1968rr} allows the equations of motion to be separated, and the Hamiltonian effectively splits into independent radial and angular parts. Consequently, depending on the values of the conserved quantities, separate forbidden regions can be defined for the radial and angular motions. In the present case, however, separability is broken, and the effective potential imposes joint restrictions on the radial and angular coordinates.

To facilitate the visualization of the forbidden regions over a finite coordinate domain, it is convenient to compactify the radial coordinate and introduce the variables
$u=\frac{r-r_+}{r-r_-}$ and $y=\cos\theta$ so that $0\leq u\leq 1$ and $-1\leq y\leq 1$.
In terms of the variable $u$ one finds that $r=\frac{r_+-r_- u}{1-u}$, $\Delta=(r_+-r_-)^2\frac{u}{(1-u)^2}$ , $a^2=r_+r_-$ and the effective potential reads
\begin{equation}
    V_{\text{eff}}(u,y)=\dfrac{1}{1-y^2}\left[a\left(1-y^2\right)-L_z\right]^2-\dfrac{1}{Q(u,y)}\left[\left(\dfrac{r_+-r_-u}{1-u}\right)^2+a^2-aL_z\right]^2.
    \label{VV}
\end{equation}
In analyzing the forbidden regions, we are particularly interested in identifying the so-called {\it pockets}: compact regions of allowed coordinate values that are either completely enclosed or connected to the exterior through a narrow gate. As suggested in \cite{Cunha:2015yba}, the emergence of such pockets may signal the presence of chaotic geodesics. Since the equations of motion are non-separable in our case, we may, in principle, expect such geodesics to occur.

\begin{figure}[h!]
    \centering


    \begin{subfigure}[b]{0.32\textwidth}
        \centering
        \includegraphics[width=\linewidth]{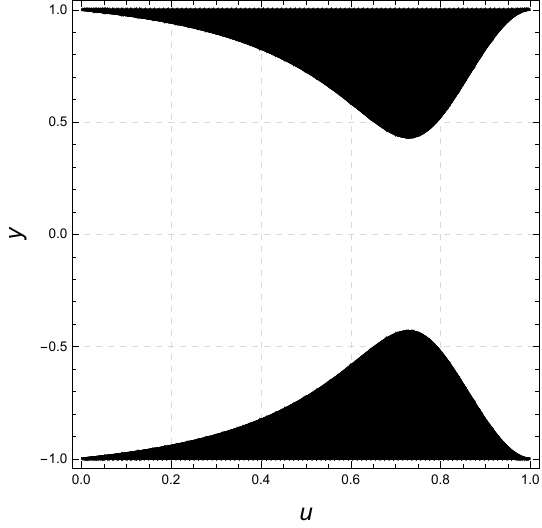}
        \caption{$\beta_1=10^{-5}$, $L_z=-6$}
        \label{fig:plot1}
    \end{subfigure}
    \hfill
     \begin{subfigure}[b]{0.32\textwidth}
        \centering
        \includegraphics[width=\linewidth]{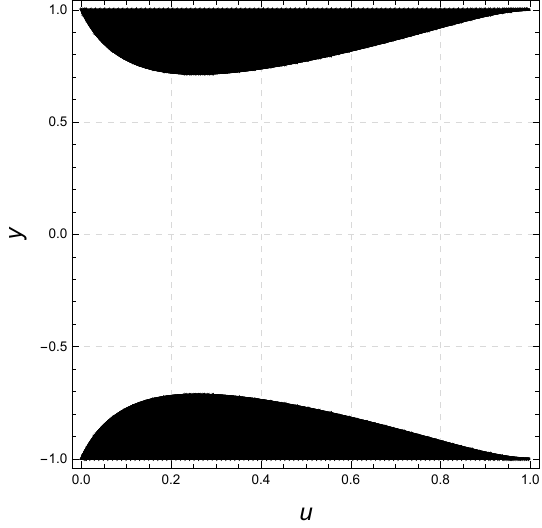}
        \caption{$\beta_1=10^{-5}$, $L_z=2.4$}
        \label{fig:plot4}
    \end{subfigure}
    \hfill
     \begin{subfigure}[b]{0.32\textwidth}
        \centering
        \includegraphics[width=\linewidth]{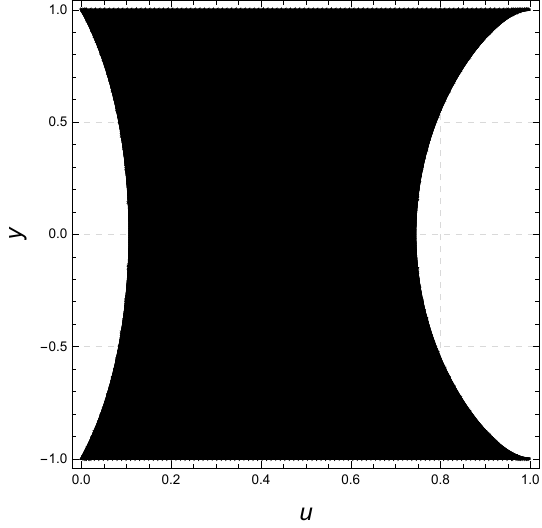}
        \caption{$\beta_1=10^{-5}$, $L_z=5$}
        \label{fig:plot7}
    \end{subfigure}
    \caption{\footnotesize The forbidden regions obtained for the deformed Kerr metric for different values of the parameter $L_z$, with a fixed rotation parameter $a=0.9$ ($M_0=1$). }
    \label{fig:forbiddenregion}

\end{figure}

Figure~\ref{fig:forbiddenregion} shows the forbidden regions for our choice of the deformation function $F(r,\theta)$ (\ref{21}) and for various values of the parameter $L_z$. These regions are qualitatively similar to those found in the Kerr case, with only small deformations induced by $\beta_1$.
The regions of allowed coordinate values are always located near asymptotic infinity and in the vicinity of the horizon. For certain parameter values, these regions are separated by a narrow gate, which eventually closes completely. However, this does not lead to the formation of a pocket.
The absence of pockets within the range of the parameters explored here does not, by itself, rule out the possibility of chaotic geodesic motion. A more detailed analysis would be required to establish whether the system admits additional conserved quantities or exhibits chaotic trajectories. Nevertheless, the absence of pockets may be regarded as an indication that chaotic motion is unlikely to occur in the system. A definitive conclusion would require a more thorough investigation, which lies beyond the scope of the present work.


\begin{figure}[h!]
    \centering


    \begin{subfigure}[b]{0.32\textwidth}
        \centering
        \includegraphics[width=\linewidth]{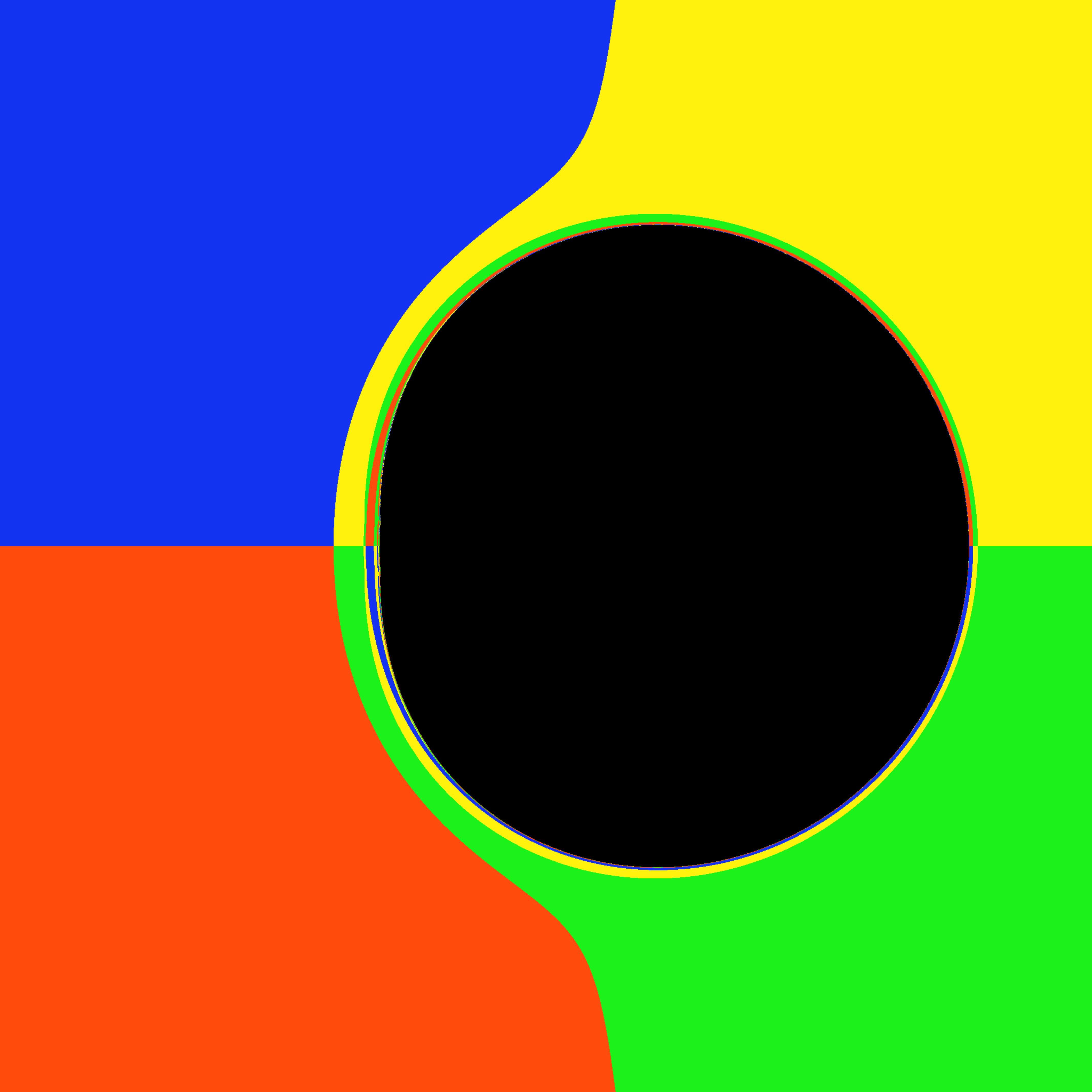}
        \caption{$\beta_1=10^{-5}$}
        \label{fig:nonseparableKerrshadow_a}
    \end{subfigure}
    \hfill
        \begin{subfigure}[b]{0.32\textwidth}
        \centering
        \includegraphics[width=\linewidth]{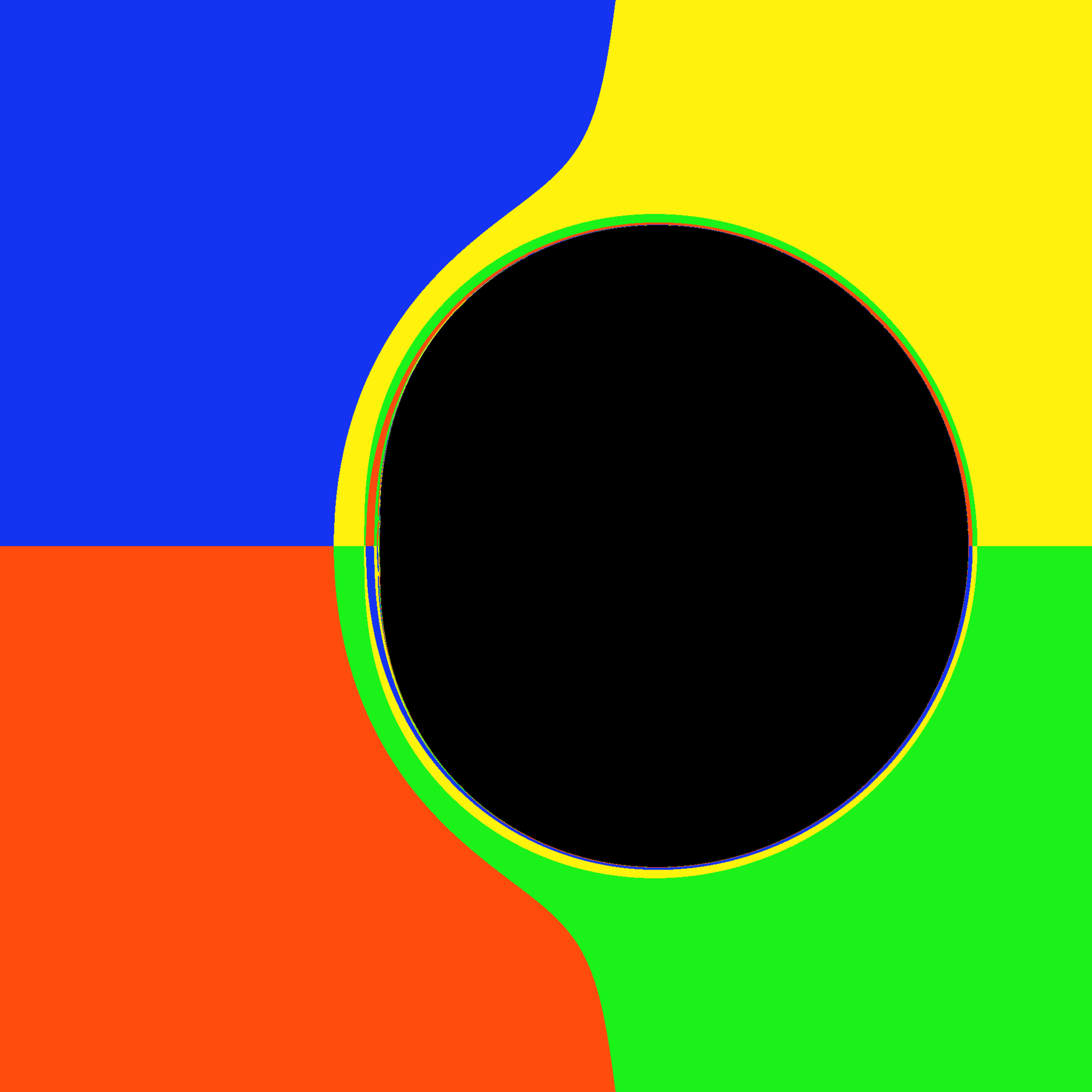}
        \caption{$\beta_1=0.1$}
        \label{fig:nonseparableKerrshadow_d}
    \end{subfigure}  
      \hfill
    \begin{subfigure}[b]{0.32\textwidth}
        \centering
        \includegraphics[width=\linewidth]{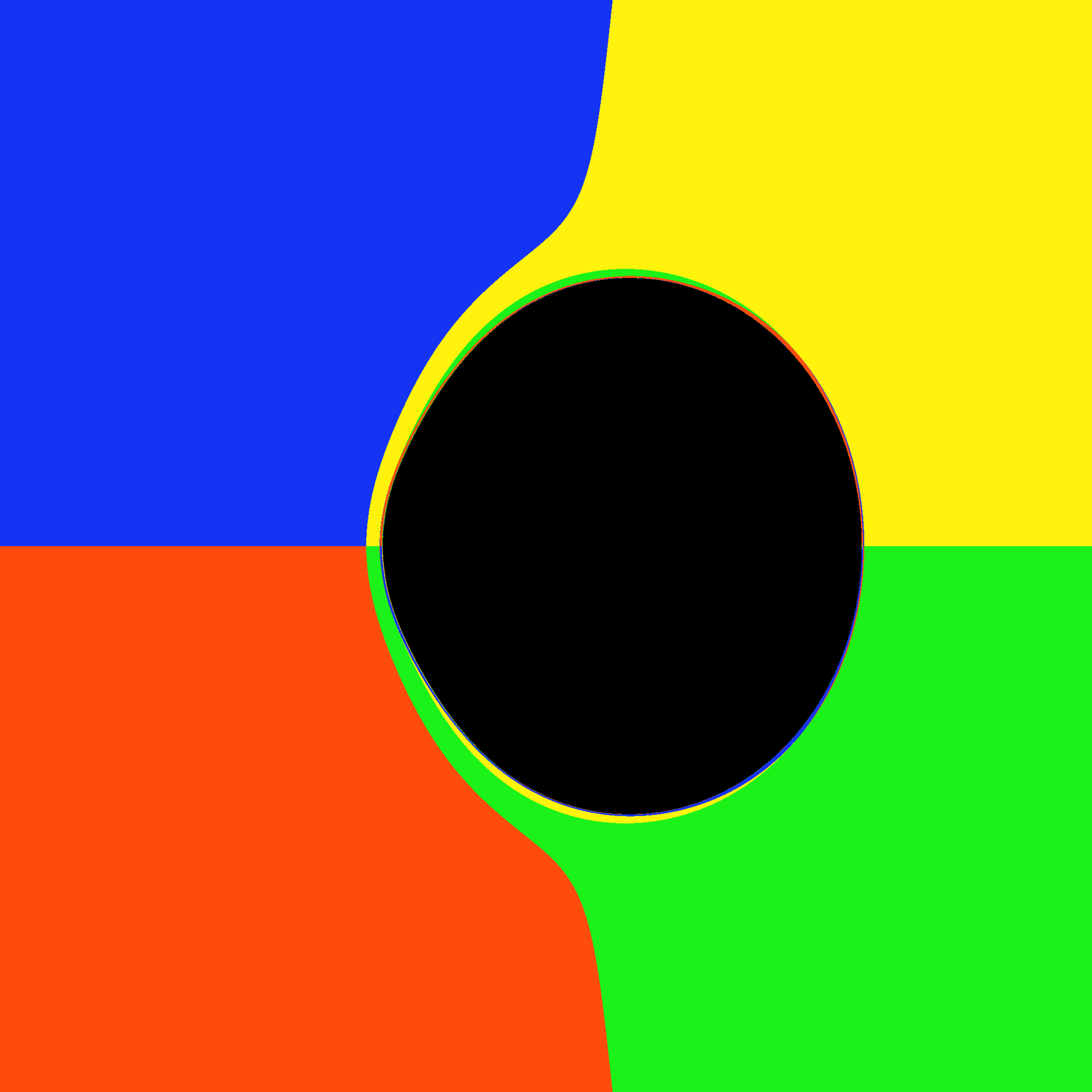}
        \caption{$\beta_1=20$}
        \label{fig:nonseparableKerrshadow_i}
    \end{subfigure}
    \caption{\footnotesize Shadows produced by  the deformed Kerr black hole with a rotation parameter $\frac{a}{M_0}=0.9$, as seen by an observer located in the equatorial plane at a distance $r_o\approx 100M_0$.}
    \label{fig:nonseparableKerrshadow}
\end{figure}

In this work, we are interested in the shadows cast by the compact objects under consideration. Figure~\ref{fig:nonseparableKerrshadow} shows the shadows corresponding to the deformed Kerr metric. The shadows are calculated for $a/M_0=0.9$ (a value of the rotation parameter chosen to enhance possible effects of non-separability) and for different values of $\beta_1$, including relatively large, but still allowed, values satisfying $\beta_1<45.56$.
As can be seen from the figure, the deformation of the Kerr metric introduced in this work, which breaks the separability of the variables, leads to relatively small changes in the shape of the shadow compared to the Kerr case. In particular, we find no luminous structures within the interior of the shadow. For relatively large values of $\beta_1$, the shadow may exhibit visible deviations from the Kerr shape. However, such large values of $\beta_1$ are unlikely to be realized in physical situations. We therefore consider them here primarily to demonstrate that even for large deformations, no additional internal structures emerge within the shadow.

It is also important to emphasize that our analysis has been restricted to a single choice of the deformation function $F(r,\theta)$ that breaks separability while satisfying the conditions discussed above. It is not excluded that more complicated forms of this function may potentially give rise to additional structures, such as pockets, in the forbidden regions. Investigating these possibilities is left for future work.

\bigskip

\section{Deformations of the Kerr-like wormhole, null geodesics and the shadows}

\subsection{Deformations of the metric}

In order to have a wormhole geometry instead of a black hole 
one has to demand that $Q(r,\theta)>0$ everywhere in the region $r\geq r_+$. Then the radial coordinate $\rho$ defined in (\ref{rho}) has two branches
$\rho>0$ and $\rho<0$ that are two sides of the wormhole, each of which is asymptotically flat. 
Since $r(-\rho)=r(\rho)$ the spacetime is $Z_2$ symmetric. The stationary set of this isometry is where $\rho=0$ or $r=r_+$. This is the throat of the wormhole, as we show in Appendix B.

In the Kerr-like wormhole of \cite{Bueno:2017hyj} 
one chooses the respective mass function to be $M(r,\theta)=M_0/(1+\lambda^2)$ independent of the angle $\theta$ so that 
$Q(r)=\Delta(r)+\frac{2M_0\lambda^2 r}{1+\lambda^2}>0$ for $r\geq r_+$. The minimum of $Q(r)$ is for $r=r_+$ where it takes the value $Q(r_+)=\frac{2M_0\lambda^2 r_+}{1+\lambda^2}>0$ that is small for small values of the deformation parameter $\lambda$. The horizon will appear for $\lambda=0$ otherwise it is replaced by a long wormhole throat. The ring singularity at $r=0, \theta=\pi/2$ is not present since everywhere in the spacetime  $r\geq r_+$.
This is the standard mechanism of mimicking the horizon as introduced in \cite{Damour:2007ap}.  Here we wish to modify this construction by
introducing the deformations that break the separability of the geodesic equation while preserving the wormhole structure and the symmetries of the original Kerr metric.
We  note that preserving  the symmetries of the Kerr metric allows the metric modifications that have nontrivial dependence on the angle $\theta$.
Additionally, in order to preserve the symmetry under reflection $\theta\rightarrow \pi-\theta$ of the Kerr metric the dependence of the metric deformation on the angle $\theta$ is convenient to express in terms of  $\sin\theta$. Since this possibility arises only in the presence of rotation (otherwise the $O(3)$ symmetry of the static spherically symmetric metric  forbids such modifications)
the dependence on $\theta$ in $Q(r,\theta)$ should disappear in the limit $a\rightarrow 0$.

Altogether this is achieved by making the mass function dependent on the angle $\theta$. Our choice is the following
\be
M(r,\theta)=\frac{M_0}{1+\lambda^2}(1-h(r,\theta))\, , \ \ h(r, \theta)=\lambda^2\beta_2\frac{a^2}{r^2}\sin^2\theta\, ,
\lb{24}
\ee
where $\beta_2$ is a dimensionless deformation parameter. This choice guarantees that when $\lambda=0$ the Kerr metric is restored.
We then find that
\be
Q(r,\theta)=\Delta(r)+ \frac{2M_0\lambda^2 r}{1+\lambda^2}\left(1+\beta_2\frac{a^2}{r^2}\sin^2\theta\right)\, .
\lb{25}
\ee
The condition that $Q(r_+)>0$ is satisfied for positive $\beta_2$. On the other hand, the mass function (\ref{24}) is positive if $\lambda^2\beta_2<1$ so that
$0<\lambda^2\beta_2<1$. Taking that $\lambda$ is a small parameter this is a very mild restriction on the values of $\beta_2$. 

\subsection{Forbidden/allowed regions}

In order to visualize  the forbidden region for null geodesics in the spacetime of the deformed Kerr-like wormhole  it is convenient to introduce the compact 
coordinates: $y=\cos\theta$ as before and the radial coordinate $x$ defined by $x^2=\frac{r^2-2M_0r+a^2}{r^2+a^2}$ which ranges as follows $-1\leq x\leq 1$,
$x=0$ corresponds to the throat $r=r_+$. We introduce the function $\gamma(x)=1+\sqrt{1-\bar{a}^2(1-x^2)^2}$, where $\bar{a}=a/M_0$.
In terms of the new coordinate $x$ one finds that 
\be
r=\frac{M_0\gamma(x)}{(1-x^2)}\, , \ \ \Delta=\frac{2M_0^2x^2\gamma(x)}{(1-x^2)^2}
\lb{26}
\ee
and
\be
Q(x,y)=\frac{2M_0^2}{1+\lambda^2}\bar{Q}(x,y)\, , \ \ \bar{Q}(x,y)=\frac{(x^2+\lambda^2)\gamma(x)}{(1-x^2)^2}+\frac{\lambda^2\beta_2\bar{a}^2(1-x^2)(1-y^2)}{\gamma(x)}\, .
\lb{27}
\ee
Then the effective potential takes the form,
\be
&& V_{\text{eff}}(x,y)=M_0^2{\cal V}(x,y)\, , \nonumber \\
&& {\cal V}(x,y)=\frac{1}{(1-y^2)}\left((1-y^2)\bar{a}-\bar{L}_z\right)^2-\frac{1+\lambda^2}{2\bar{Q}(x,y)}\left(\frac{2\gamma(x)}{(1-x^2)^2}-\bar{a}\bar{L}_z\right)^2\, ,
\lb{28}
\ee
where we introduced $\bar{L}_z=L_z/M_0$.

\begin{figure}[htbp]
    \centering


    \begin{subfigure}[b]{0.32\textwidth}
        \centering
        \includegraphics[width=\linewidth]{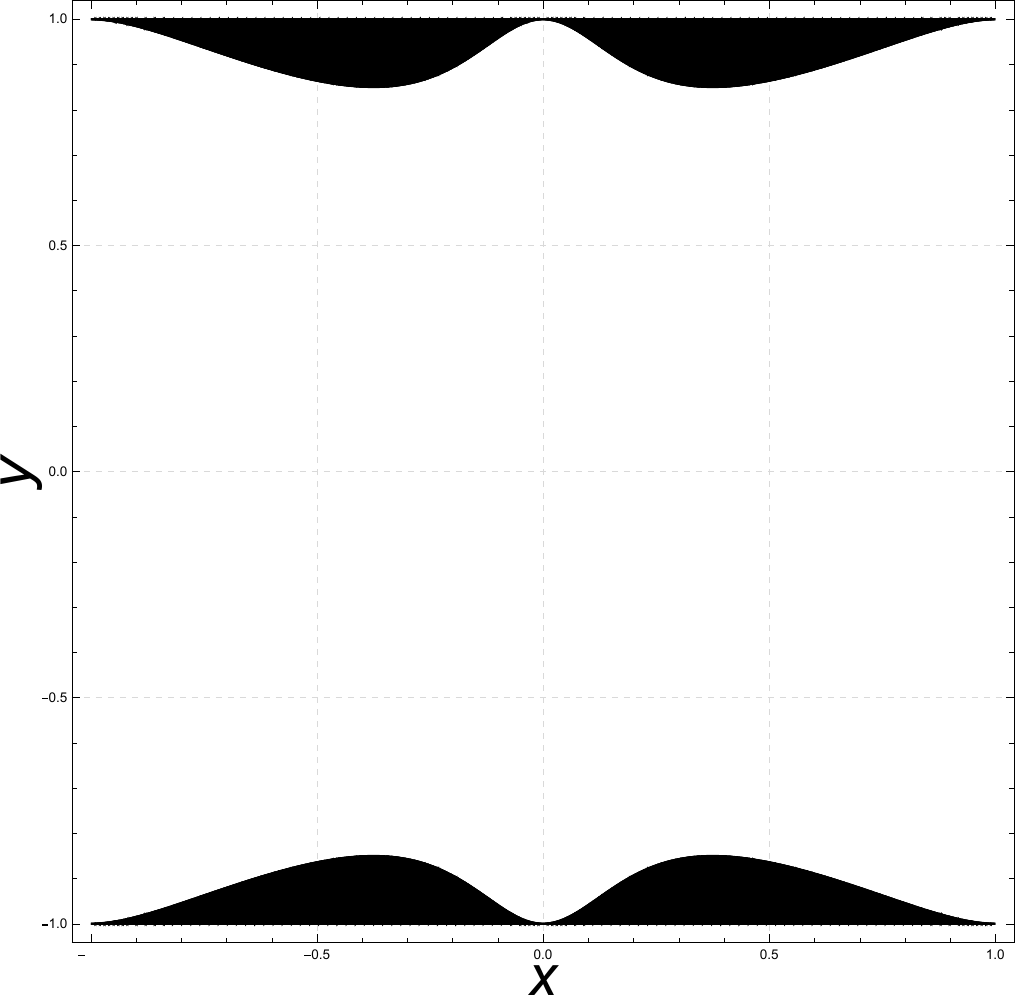}
        \caption{$\bar{L}_z=2$}
        \label{fig1}
    \end{subfigure}
    \hfill
    \begin{subfigure}[b]{0.32\textwidth}
        \centering
        \includegraphics[width=\linewidth]{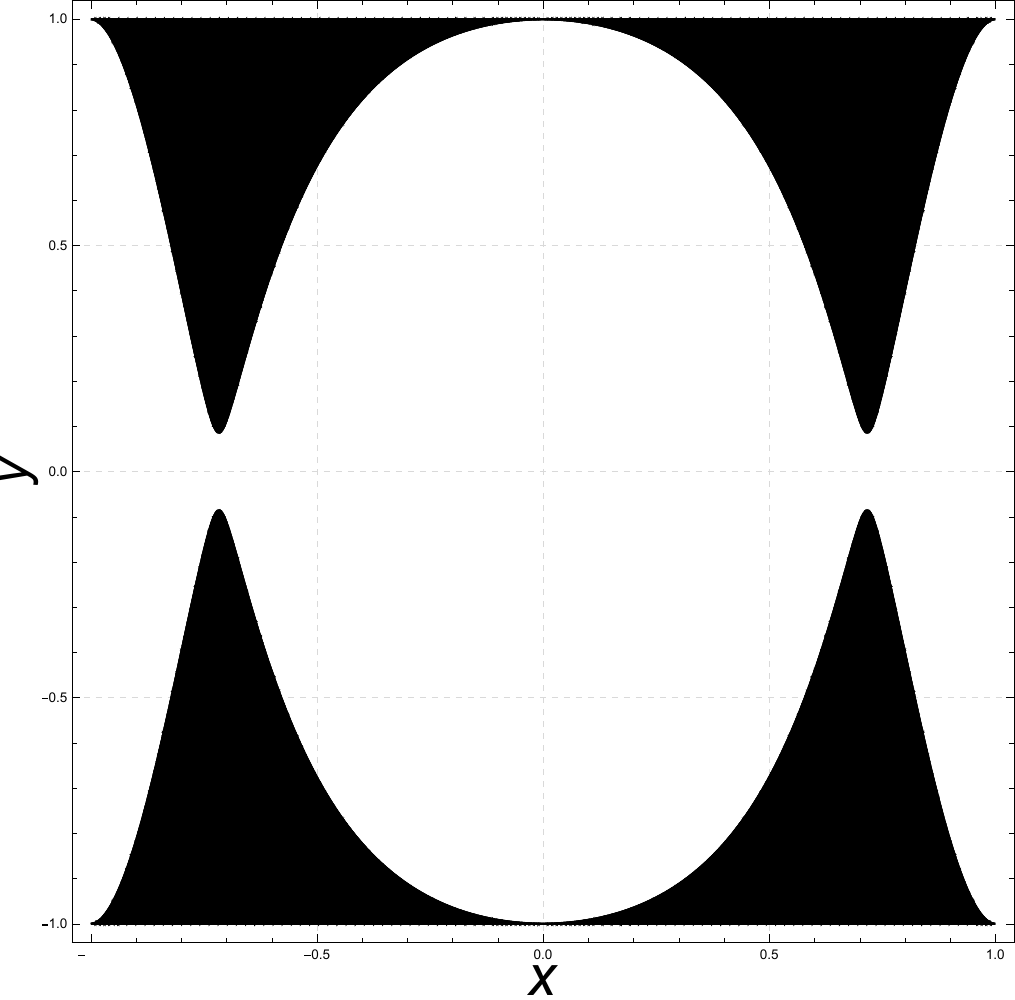}
        \caption{$\bar{L}_z=-6.8$}
        \label{fig2}
    \end{subfigure}
    \hfill
    \begin{subfigure}[b]{0.32\textwidth}
        \centering
        \includegraphics[width=\linewidth]{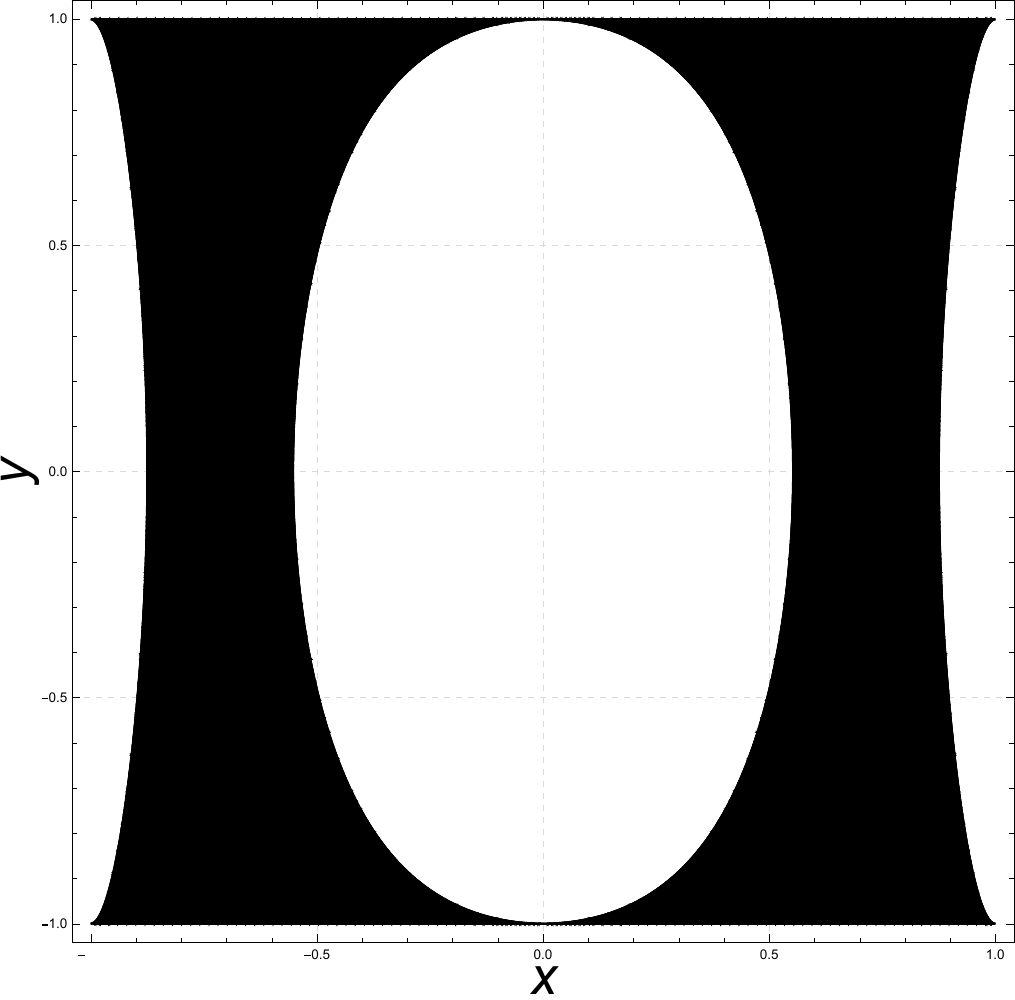}
        \caption{$\bar{L}_z=-10$}
        \label{fig3}
    \end{subfigure}

    \caption{\footnotesize The forbidden regions obtained for the deformed Kerr-like wormhole for different values of angular momentum  $\bar{L}_z$  for fixed parameters $\bar{a}=0.9$, 
    $\lambda=10^{-5}$, $\lambda^2\beta_2 = 10^{-5}$.}
    \label{figfig}

\end{figure}

Figure~\ref{figfig}  shows the forbidden regions for the Kerr-like wormhole. We find that the forbidden and allowed regions are symmetric under the transformations 
$x\to -x$ and $y\to -y$. This is, of course, a manifestation of the underlying symmetries of the wormhole under $\rho\to -\rho$ and $\theta\to\pi-\theta$.
Two symmetric gates are clearly visible. Depending on the values of the parameters, three distinct configurations can arise:

\noindent (i) Two open gates: geodesics can propagate from one asymptotic infinity to the other. As the parameters vary, the gates become increasingly narrow forming a pocket.

\noindent (ii) Two closed gates: communication between the two asymptotic infinities is no longer possible. Instead, a cavity of allowed regions forms at the center, within which the corresponding null geodesics remain completely confined. This is the pocket discussed earlier.

\noindent  (iii) Disappearance of the central cavity: the cavity of allowed regions disappears, and the two asymptotic regions become separated by a forbidden region.

\bigskip

\begin{figure}[h!]
        \centering
        \includegraphics[width=0.35\columnwidth]{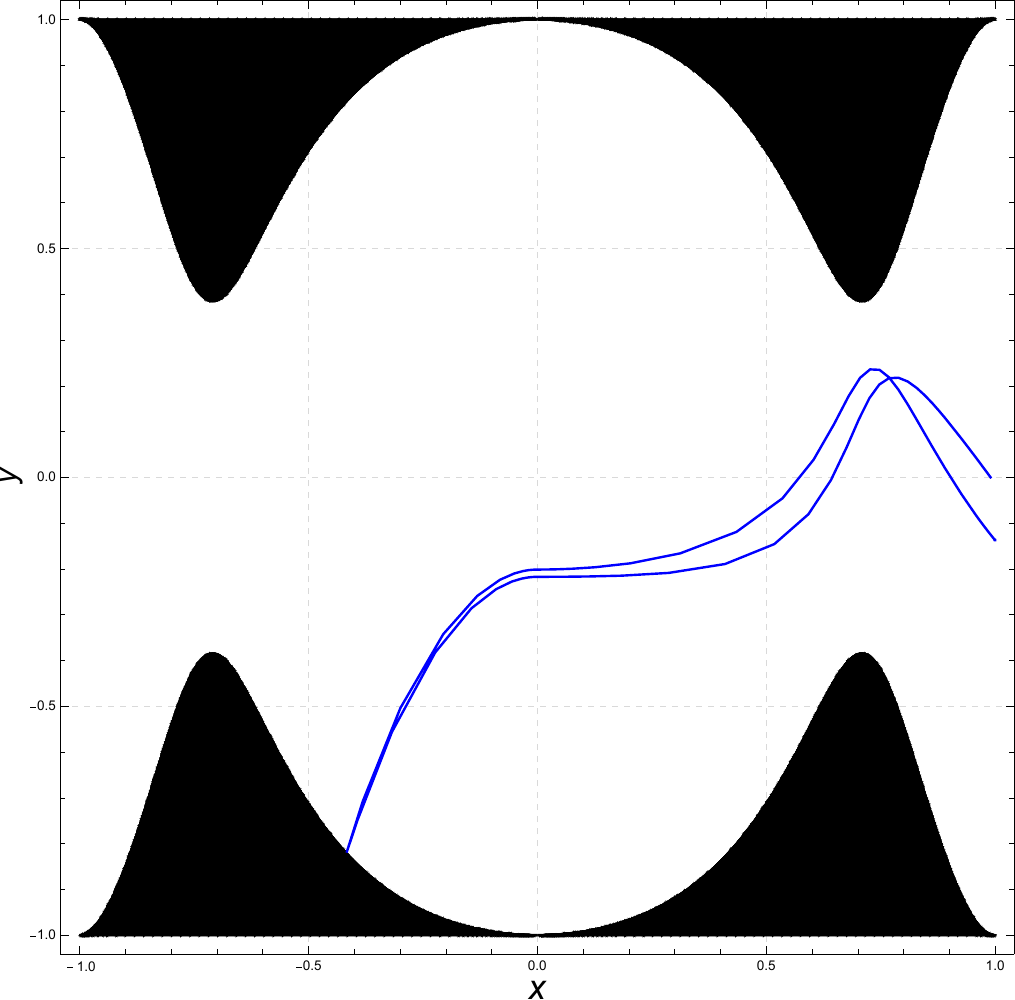}
    \caption{\footnotesize Example of a regular geodesic that passes into the other universe, is reflected at the boundary of the forbidden region on the other side of the throat and close to the  south pole and returns to the universe from which it originated.}
    \label{fig:geodesic1}
\end{figure}

We should note that the structure of the forbidden regions for $x>0$, featuring at most one gate, reproduces the structure found in the case of the deformed Kerr black hole. The appearance of two gates in the wormhole case is due to the fact that the wormhole effectively extends this structure to negative values of $x$, thereby doubling it. Thus, the appearance or absence of pockets in the allowed region has a structural origin and is determined by whether the spacetime possesses one asymptotic region, as in the Kerr-like black hole, or two asymptotic regions, as in the Kerr-like wormhole. This distinction is a fundamental feature that differentiates a black hole from its wormhole mimicker.

\begin{figure}[h!]
    \centering
    \includegraphics[width=0.35\linewidth]{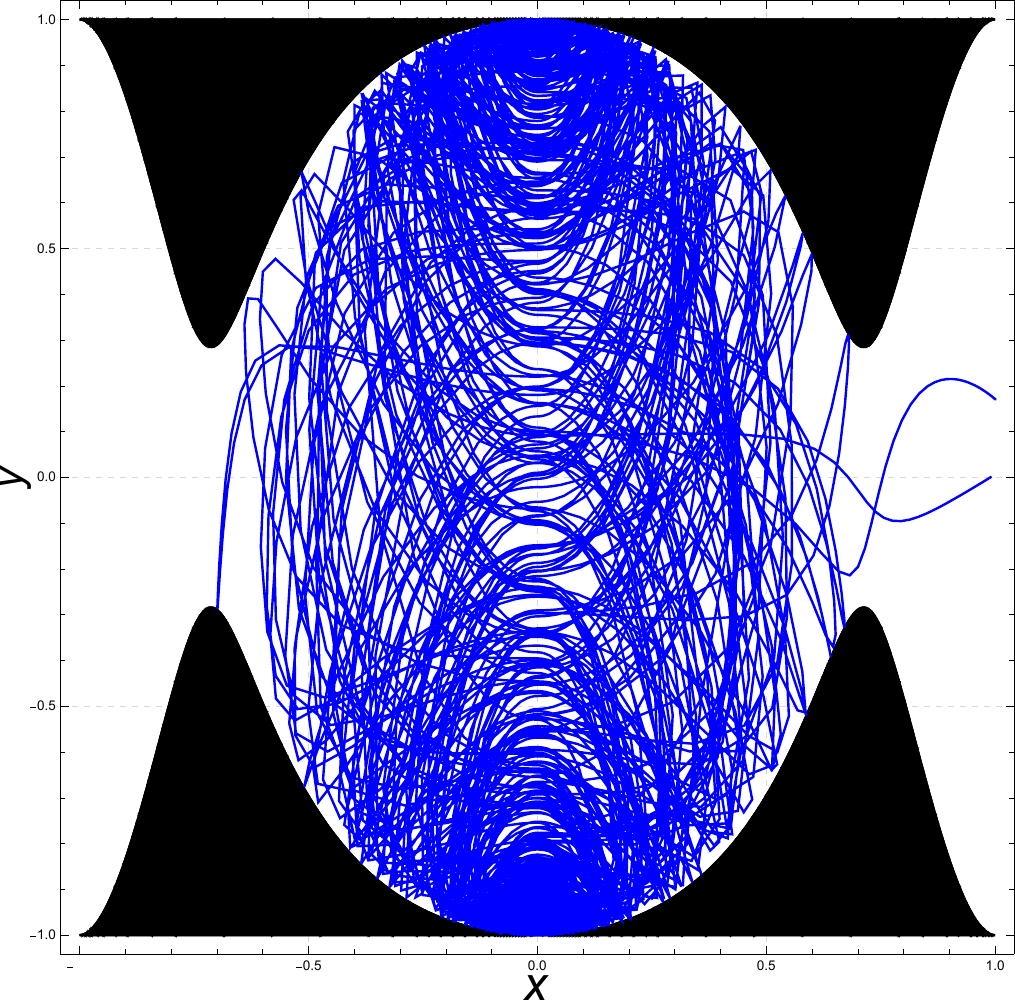}

    \caption{\footnotesize Chaotic motion of a geodesic with the parameters $\lambda=10^{-5}$, $\lambda^2\beta_2=10^{-5}$, $\bar{a}=0.9$, $\bar{L}_z=-6.47857$, $p_{x,0}=-10182.32795$, $x_0=0.99$ and $y_0=0$ that enters a ``pocket'' of the allowed region, and eventually returns to its original universe.}
    \label{fig:poincaresection1}
\end{figure}

\subsection{New features of  null geodesics}

An interesting new feature of the rotating wormhole is that a null geodesic can propagate through the throat, reach a turning point in the other universe, and then return to the universe from which it originated. An example of such a geodesic is shown in Figure \ref{fig:geodesic1}.

Another interesting feature is that the motion of null geodesics inside a pocket can become chaotic. For certain sets of the parameters, the forbidden region can form an almost closed boundary surrounding a so-called pocket \cite{Cunha:2016bjh}. A geodesic can nevertheless enter this pocket, remain trapped there for some time, and undergo chaotic motion before eventually returning to the region from which it originated.
Such behavior of null geodesics does not occur in the deformed Kerr metric, owing to the different structure of the allowed and forbidden regions. As illustrated in Figure \ref{fig:poincaresection1}, a geodesic can pass through a narrow gate in the forbidden region and enter a pocket of allowed motion. There, it repeatedly bounces off the boundary of the forbidden region, eventually returning to the universe from which it originated.
As noted in previous studies \cite{Cunha:2016bjh}, such pockets play an important role in the emergence of chaotic trajectories. They can also significantly affect the shadow cast by the object. In particular, the returning geodesics, such as the one illustrated in Figure \ref{fig:poincaresection1}, can produce the  luminous structures in the shadow that would otherwise remain dark, as we now demonstrate.

\bigskip




\subsection{The shadows}

\begin{figure}[h!]
    \centering
 \includegraphics[width=0.75\columnwidth]{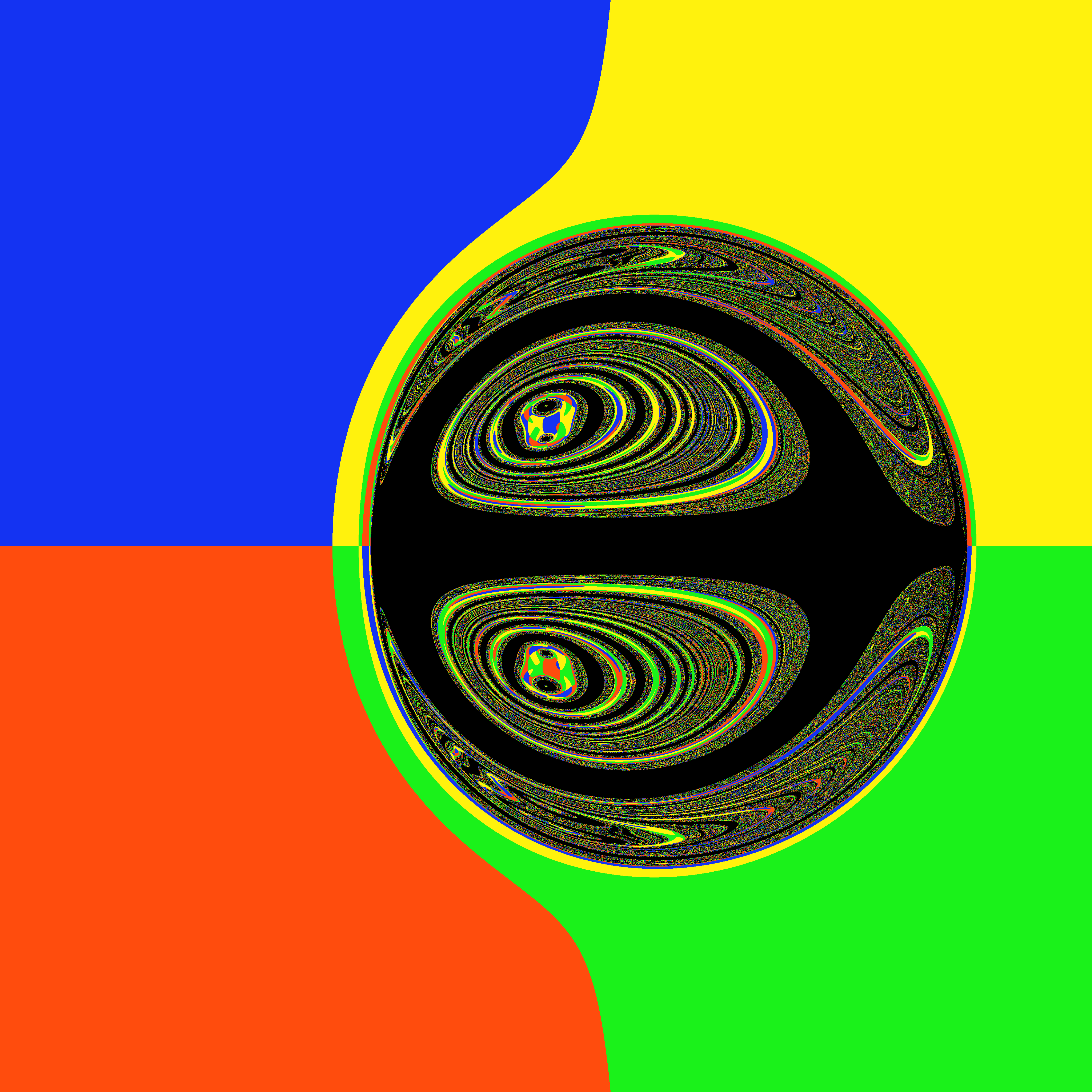}
    \caption{\footnotesize Shadow produced by a rotating wormhole with parameters $\lambda=10^{-5}$, $\lambda^2\beta_2=10^{-5}$, and $\bar{a}=0.9$, as seen by an observer located at a radial coordinate $r_o\approx 100M_0$ in the equatorial plane $\theta=\frac{\pi}{2}$. The colored structures within the shadow encode  the directions on the celestial sphere from which the corresponding light rays originate. For visualization purposes, the celestial sphere is divided into four differently colored regions. These colors do not convey any information about the observed brightness.}
    \label{fig:shadow}
\end{figure}

Analyzing the shadows of the deformed Kerr-like wormhole we find a  surprisingly different picture if compared to what we had in the case of the deformed rotating black hole. 
Figure~\ref{fig:shadow} shows
 the shadow produced by the wormhole under consideration for the following parameter values: $\lambda=10^{-5}$, $\lambda^2\beta_2=10^{-5}$, and $\bar{a}=0.9$. This shadow is seen by a distant observer located in the equatorial region at a distance $r_o\approx 100M_0$ from the wormhole. The shadow is constructed using the ray-tracing algorithm (see Appendix \ref{app:raytracing} for details). In the calculation, the observation time is taken to be $t\approx 10000M_0$, while the time needed for light to pass through the throat can be estimated by the formula \cite{Bueno:2017hyj} 
\begin{equation}
    \Delta t\sim 2M_0\left(1+\dfrac{1}{\sqrt{1-\bar{a}^2}}\right)\ln\dfrac{4}{\lambda^2},
    \label{traveltimechaotic}
\end{equation}
and for the chosen parameters it is equal to $160M_0$. Therefore, the observation time is sufficiently long to allow geodesics that can potentially reach the observer to do so.

The shadow exhibits a rich internal structure, characterized by intricate nested ring-like features embedded within an otherwise dark region. These features consist of multiple highly distorted luminous filaments, forming a complex pattern of nested structures.
These structures originate from null geodesics that penetrate the wormhole interior, reach a turning point, and subsequently escape to infinity, giving rise to distinctive lensing features within the shadow.

This picture is constructed as follows. Geodesics are traced backward from the observer in all directions. If a geodesic escapes to infinity in the other universe, it contributes to the black region in the picture. There are also black dots in the figure, which correspond to geodesics that become trapped inside a pocket and, by the end of the observation time, have not emerged into either universe. The number of such points is small, and they are all concentrated in the "noisy" regions of the picture. If, on the other hand, a geodesic traced backward from the observer returns, by the end of the observation time, to the same universe in which the observer is located and reaches a point on the celestial sphere, then this geodesic is assigned a color corresponding to the quadrant in which it arrives.

In this picture, each pixel corresponds to a separate geodesic. Its horizontal coordinate in the picture is the impact parameter, increasing from right to left, while its vertical coordinate is the initial momentum of the geodesic along the polar direction in the observer's local frame. The ability of a geodesic to return to the same universe depends not only on the impact parameter, but also on the initial momentum that takes it away from the equatorial plane. This can be seen from the presence of both colored and black pixels at the same value of the impact parameter. Geodesics with zero or nearly zero momentum of this kind correspond to the black region and form the true shadow, since such geodesics escape to infinity in the other universe. The colored regions in this picture can be divided into two classes:

\textit{(i)} Regular colored region. This region is produced by returning geodesics that remain regular throughout their motion, that is, they never enter a chaotic regime. Therefore, geodesics corresponding to nearby initial conditions remain close to each other during their evolution. As a result, the colored region appears continuous. 

\textit{(ii)} ``Noisy" colored region. This region contains a chaotic colored pattern, which also includes dark pixels. It corresponds to geodesics that enter a pocket during their motion and become chaotic there. Therefore, even geodesics with very similar initial conditions may eventually diverge strongly and reach different parts of the celestial sphere. As a result, they form a noisy pattern. 

Note that the small regions in the center of the nested colored rings correspond to $L_z=0$. The geodesics forming these regions are reflected by the effective potential near the throat, close to the poles $\theta=0$ and $\pi$.

\begin{figure}[htbp]
    \centering


    \begin{subfigure}[b]{0.32\textwidth}
        \centering
        \includegraphics[width=\linewidth]{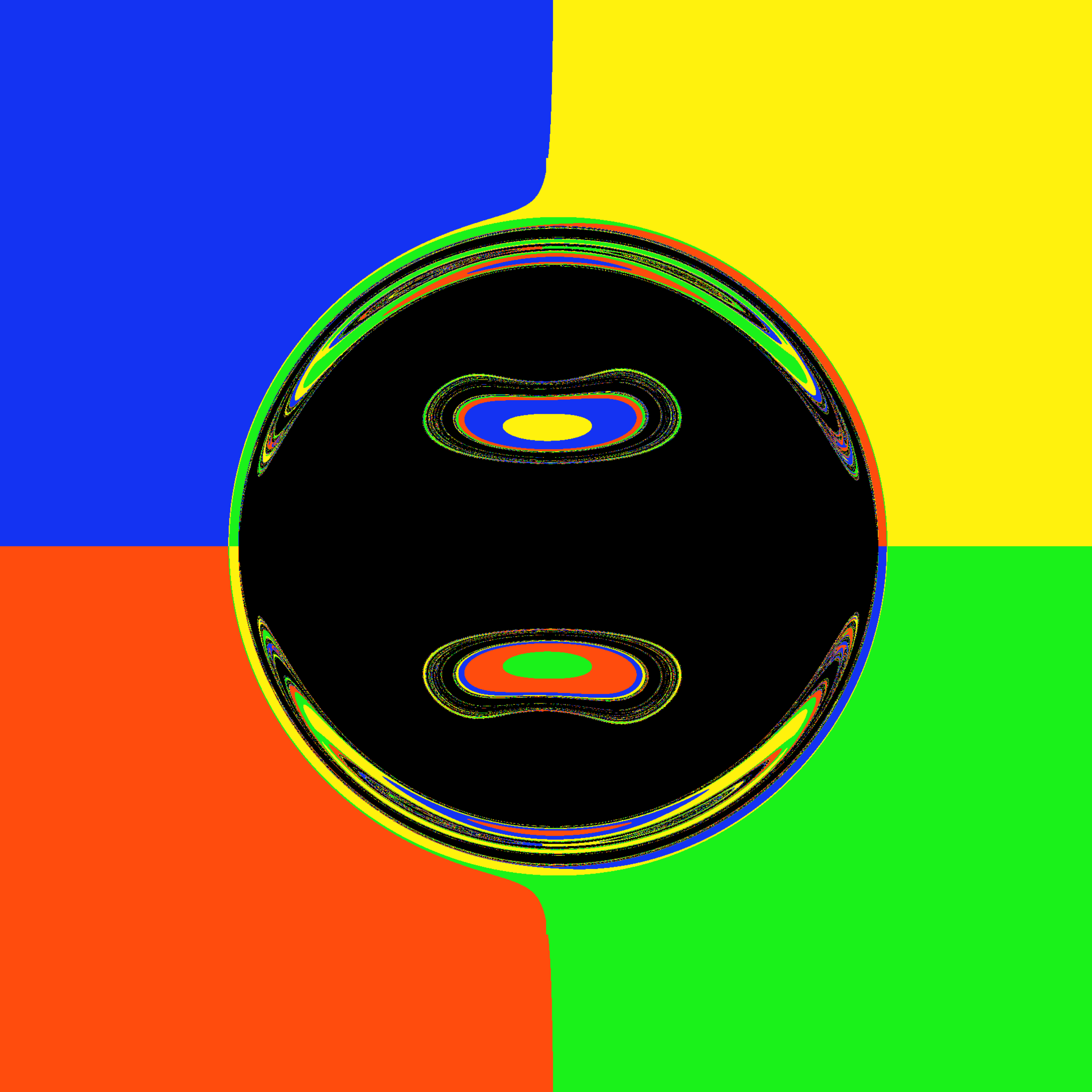}
        \caption{$\bar{a}=0.1$}
        \label{fig:shadowbeta=1e-7_1}
    \end{subfigure}
    \hfill
 \begin{subfigure}[b]{0.32\textwidth}
        \centering
        \includegraphics[width=\linewidth]{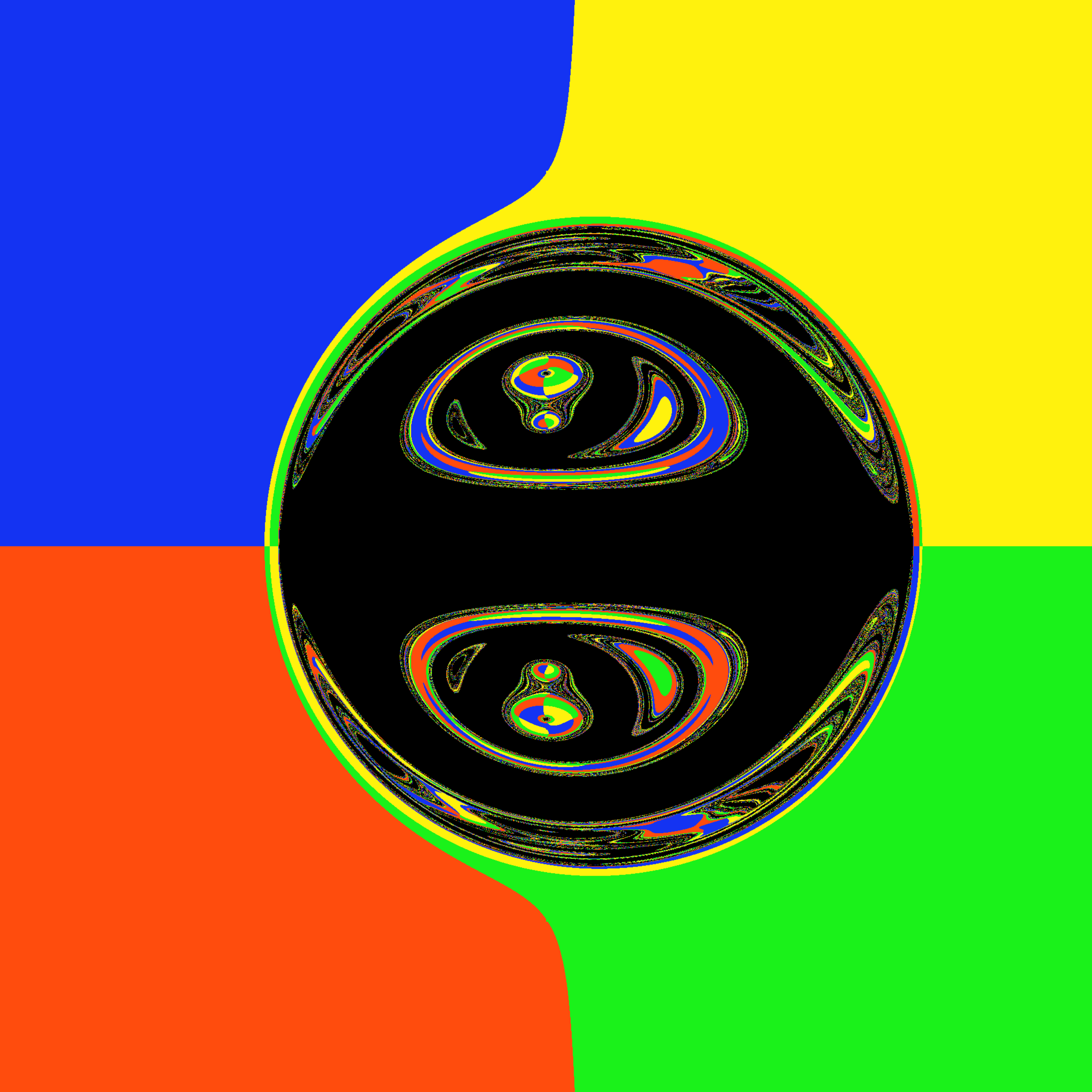}
        \caption{$\bar{a}=0.4$}
        \label{fig:shadowbeta=1e-7_4}
    \end{subfigure}
    \hfill
\begin{subfigure}[b]{0.32\textwidth}
        \centering
        \includegraphics[width=\linewidth]{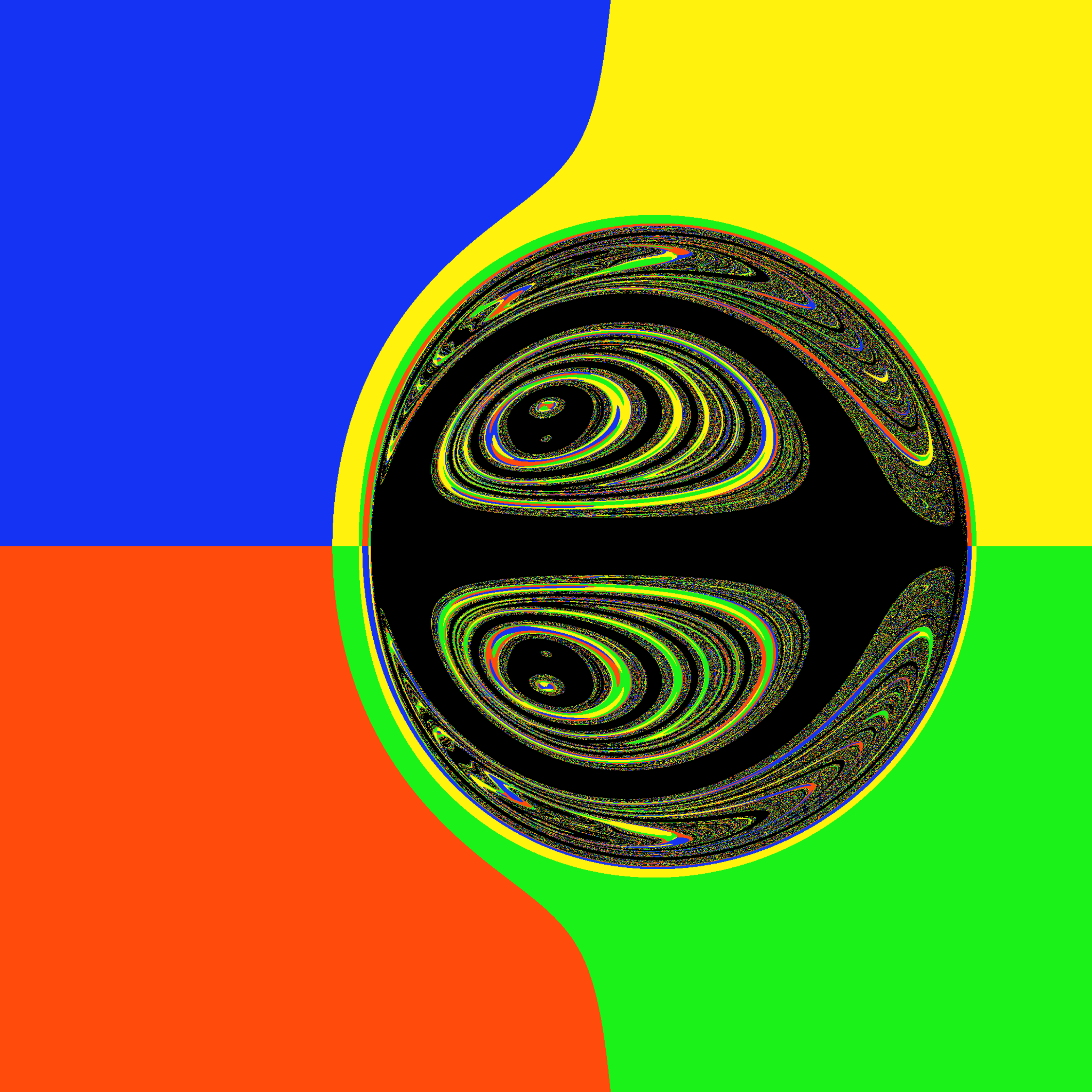}
        \caption{$\bar{a}=0.9$}
        \label{fig:shadowbeta=1e-7_9}
    \end{subfigure}

    \caption{\footnotesize Shadows produced by a wormhole with parameters $\lambda=10^{-5}$ and $\lambda^2\beta_2=10^{-7}$, as seen by an observer located in the equatorial plane at a distance $r_o\approx 100M_0$, for different values of the rotation parameter $\bar{a}$.}
    \label{fig:shadowbeta=1e-7}

\end{figure}

Figure~\ref{fig:shadowbeta=1e-7} shows the shadows for different values of the rotation parameter $\bar{a}=a/M_0$. The luminous structures become increasingly rich as the rotation parameter approaches its maximal value, $\bar{a}=1$.

All images are constructed for the same observation time. As can be seen, increasing the rotation parameter leads to a gradual deformation of the shadow, accompanied by changes in the colored structures inside it. This is expected due to the breaking of the symmetry between prograde and retrograde geodesics. Moreover, owing to the structure of the function $h(r,\theta)$, which couples the radial and polar motions, the rotation parameter $\bar{a}$ also controls the strength of this coupling. Indeed, we require the non-rotating DS wormhole to be recovered in the limit when $\bar{a}$ vanishes. Consequently, increasing the rotation parameter enhances the effects of the deformation and, in turn, increases the extent of the colored regions within the black shadow.


\subsection{ Time evolution of the shadow}

\begin{figure}[h!]
  
    \begin{subfigure}[b]{0.3\textwidth}
        \centering
        \includegraphics[width=\linewidth]{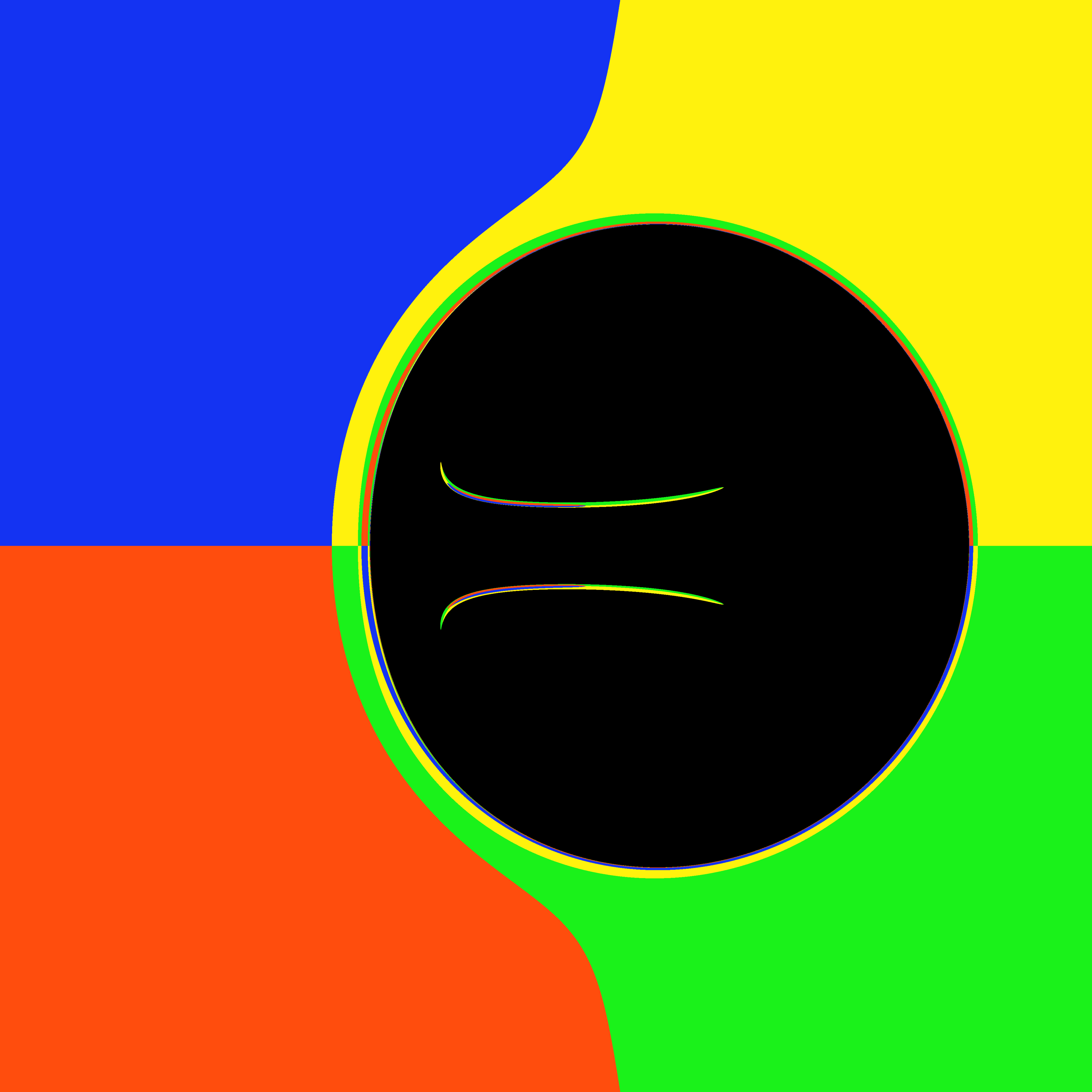}
        \caption{$t=410M_0$}
        \label{fig:shadowbeta=1e-7_1}
    \end{subfigure}
    \hfill
 \begin{subfigure}[b]{0.3\textwidth}
        \centering
        \includegraphics[width=\linewidth]{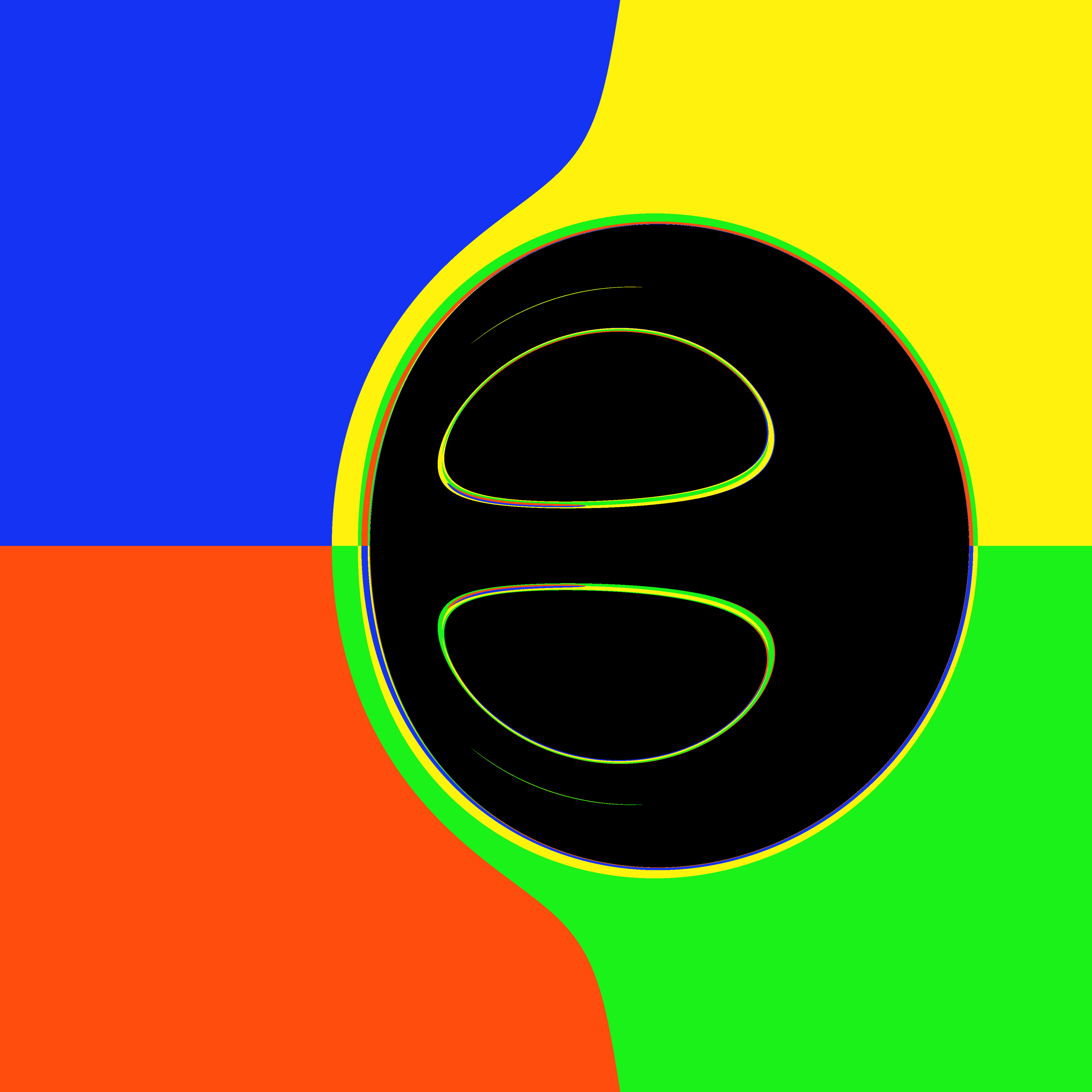}
        \caption{$t=415M_0$}
        \label{fig:shadowbeta=1e-7_4}
    \end{subfigure}
    \hfill
\begin{subfigure}[b]{0.3\textwidth}
        \centering
        \includegraphics[width=\linewidth]{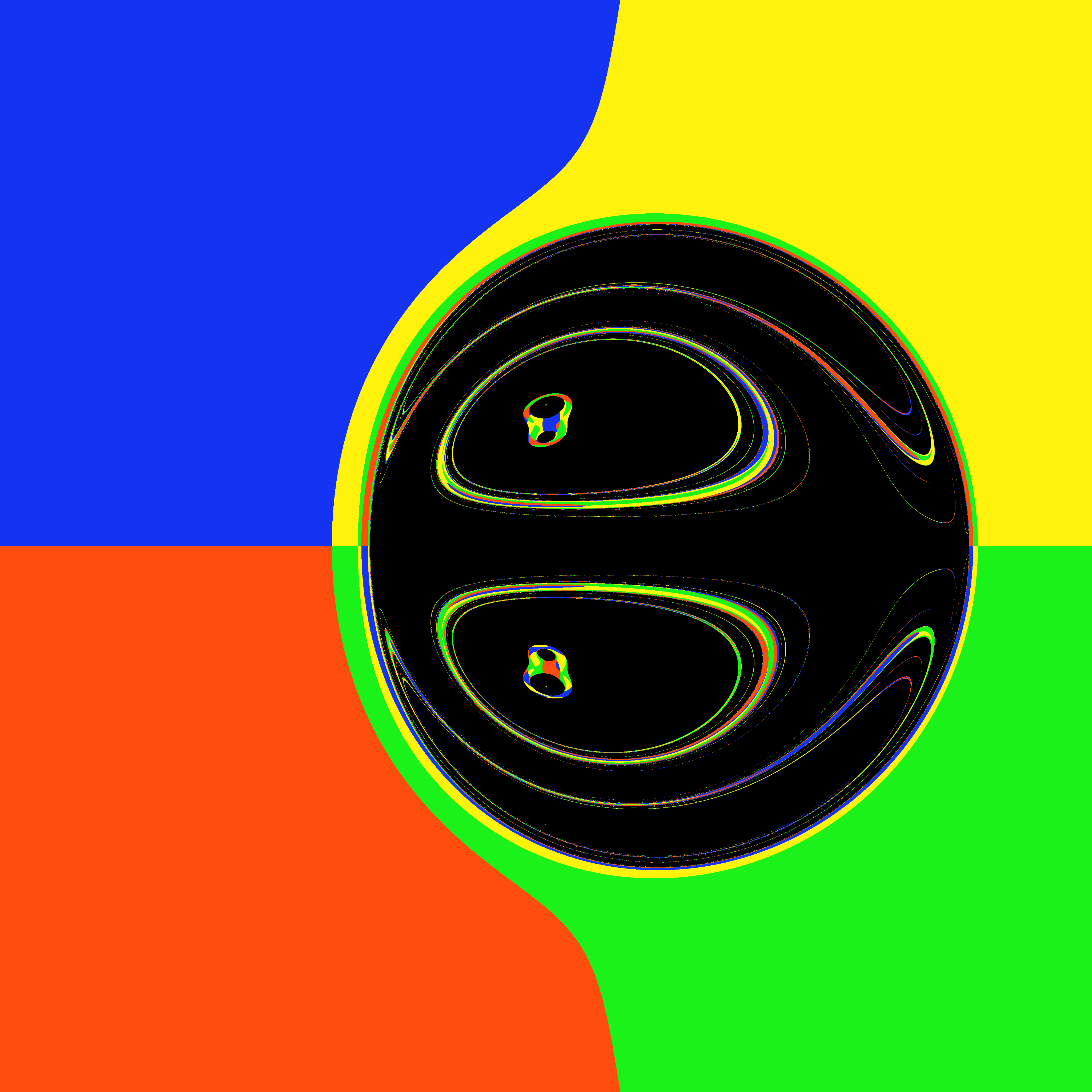}
        \caption{$t=612M_0$}
        \label{fig:shadowbeta=1e-7_9}
    \end{subfigure}
    
     \medskip

     \begin{subfigure}[b]{0.3\textwidth}
        \centering
        \includegraphics[width=\linewidth]{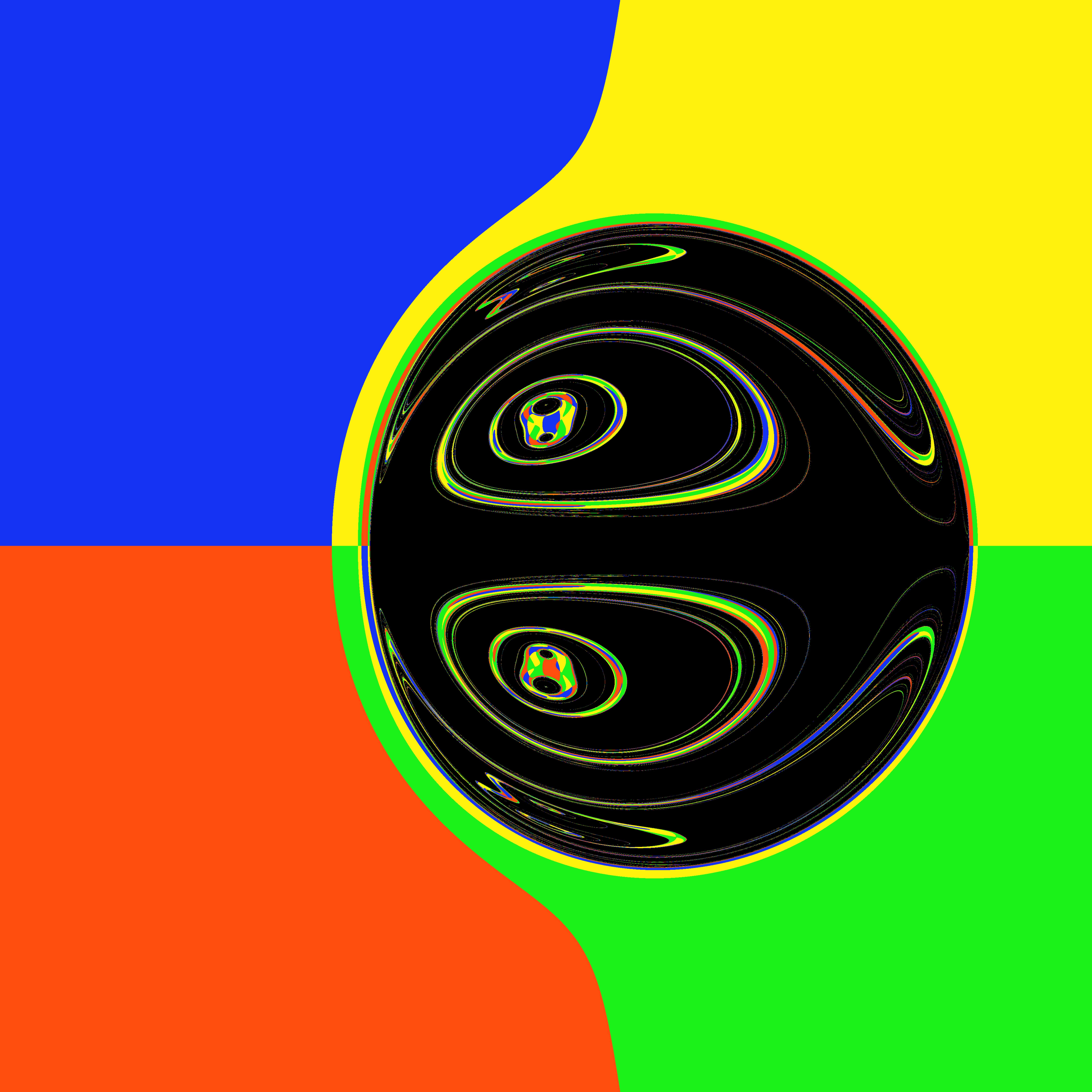}
        \caption{$t=820M_0$}
        \label{fig:shadowbeta=1e-7_1}
    \end{subfigure}
    \hfill
 \begin{subfigure}[b]{0.3\textwidth}
        \centering
        \includegraphics[width=\linewidth]{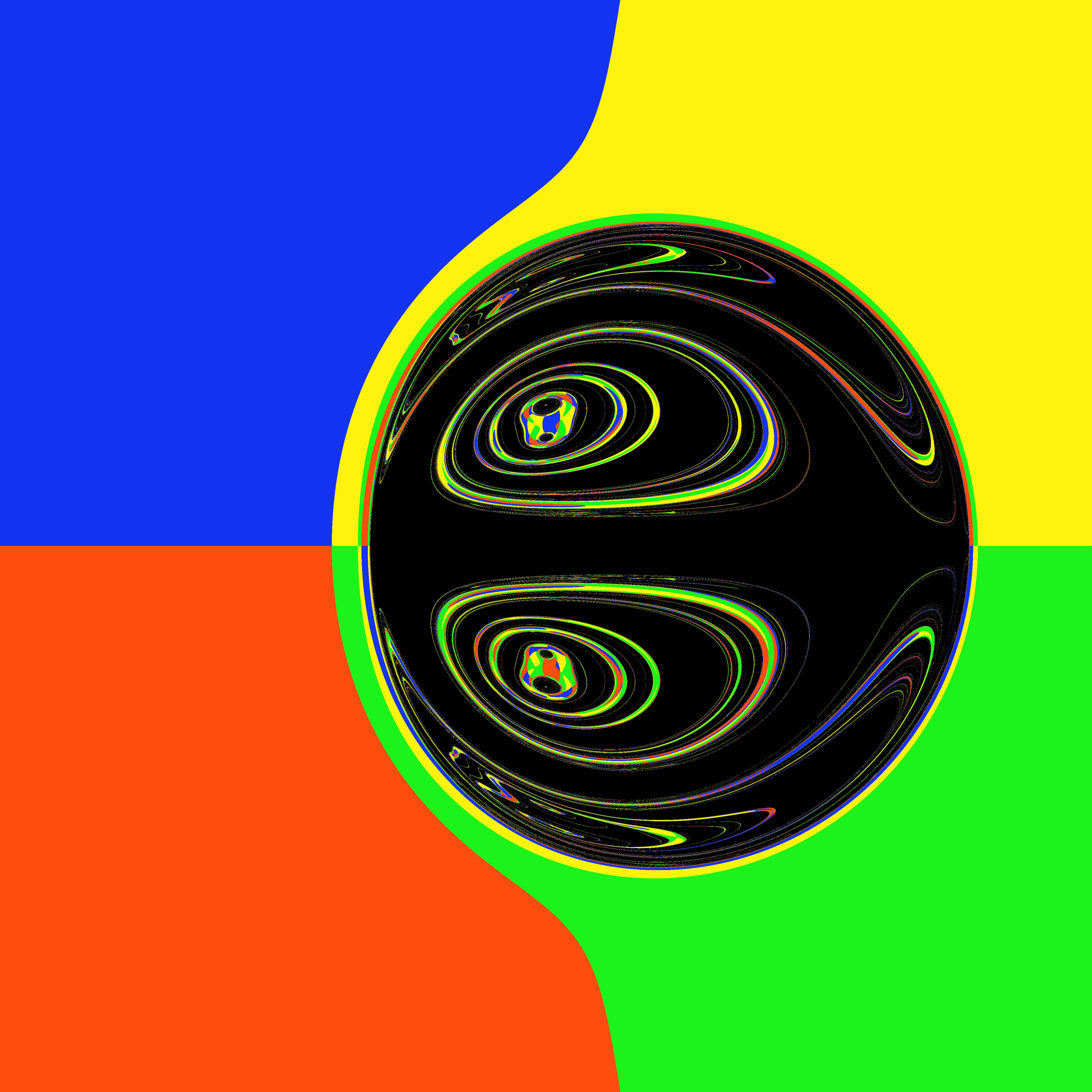}
        \caption{$t=1000M_0$}
        \label{fig:shadowbeta=1e-7_4}
    \end{subfigure}
    \hfill
\begin{subfigure}[b]{0.3\textwidth}
        \centering
        \includegraphics[width=\linewidth]{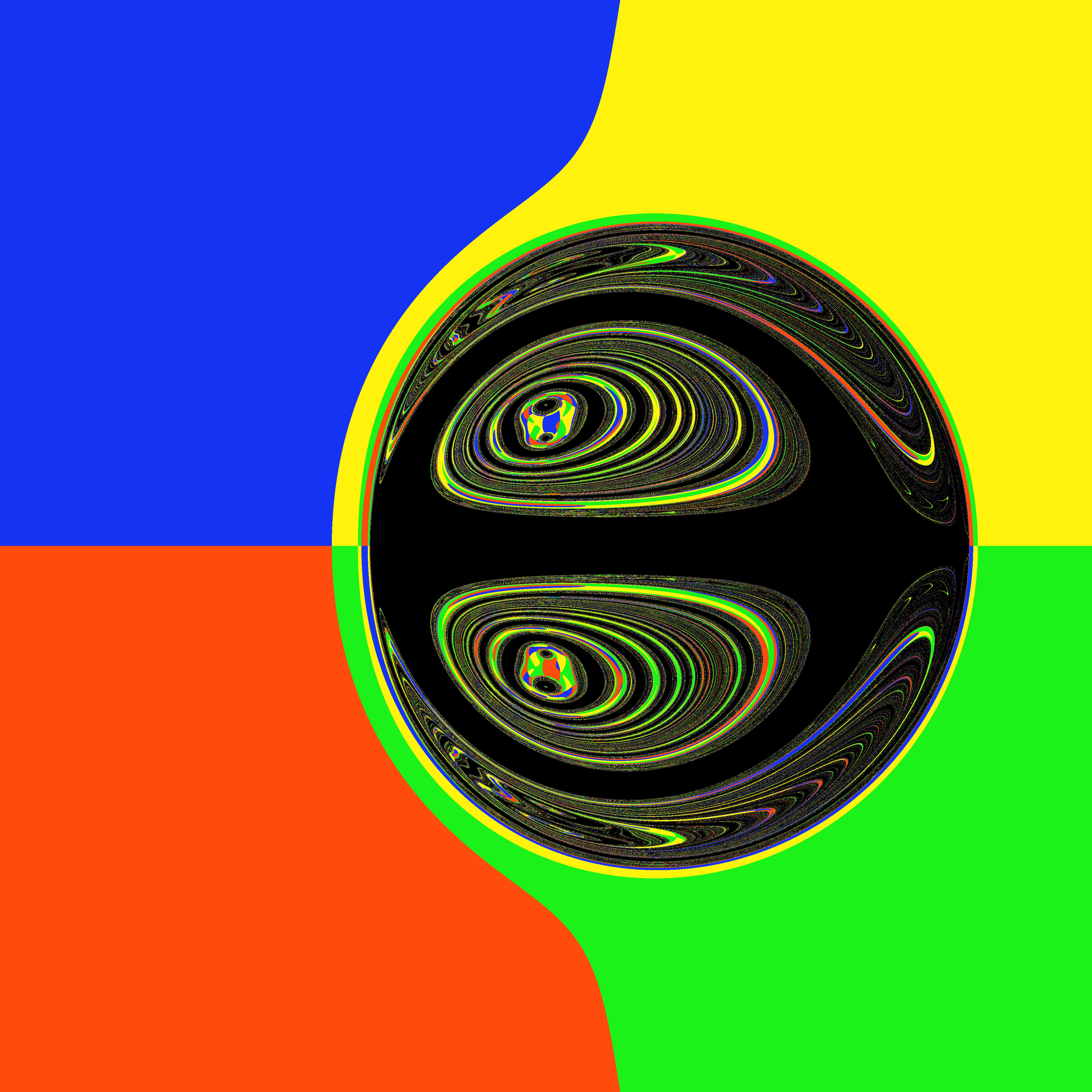}
        \caption{$t=2700M_0$}
        \label{fig:shadowbeta=1e-7_9}
    \end{subfigure}
    \caption{\footnotesize Time evolution of the shadow of the deformed Kerr-like wormhole for parameters: $\bar{a}=0.9$, $\lambda=10^{-5}$ and 
    $\lambda^2\beta_2=10^{-5}$.}
    \label{fig:timeevolution}
\end{figure}

Figure~\ref{fig:timeevolution} illustrates the time evolution of the shadow of the deformed Kerr-like wormhole. For an extended period of time, of order $400M_0$, the shadow remains completely dark, as in the case of the Kerr black hole. This time corresponds to the time required for light rays to propagate from the source on the celestial sphere to the compact object, traverse the throat region, and return to the observer. In our simulations, the celestial sphere and the observer are located at radial distances of $120M_0$ and $100M_0$, respectively. Luminous structures then begin to emerge, initially in the form of concentric rings. As time progresses, an increasing number of rings appear, and at times of order $1000M_0$, the fine structure associated with chaotic geodesics becomes visible within the shadow. A more detailed time evolution of the shadow, up to $\Delta t=10000M_0$, can be found in \cite{shadowformingvideo}.

\subsection{Dependence on the strength of metric perturbations}

\begin{figure}[h!]
  
    \begin{subfigure}[b]{0.3\textwidth}
        \centering
        \includegraphics[width=\linewidth]{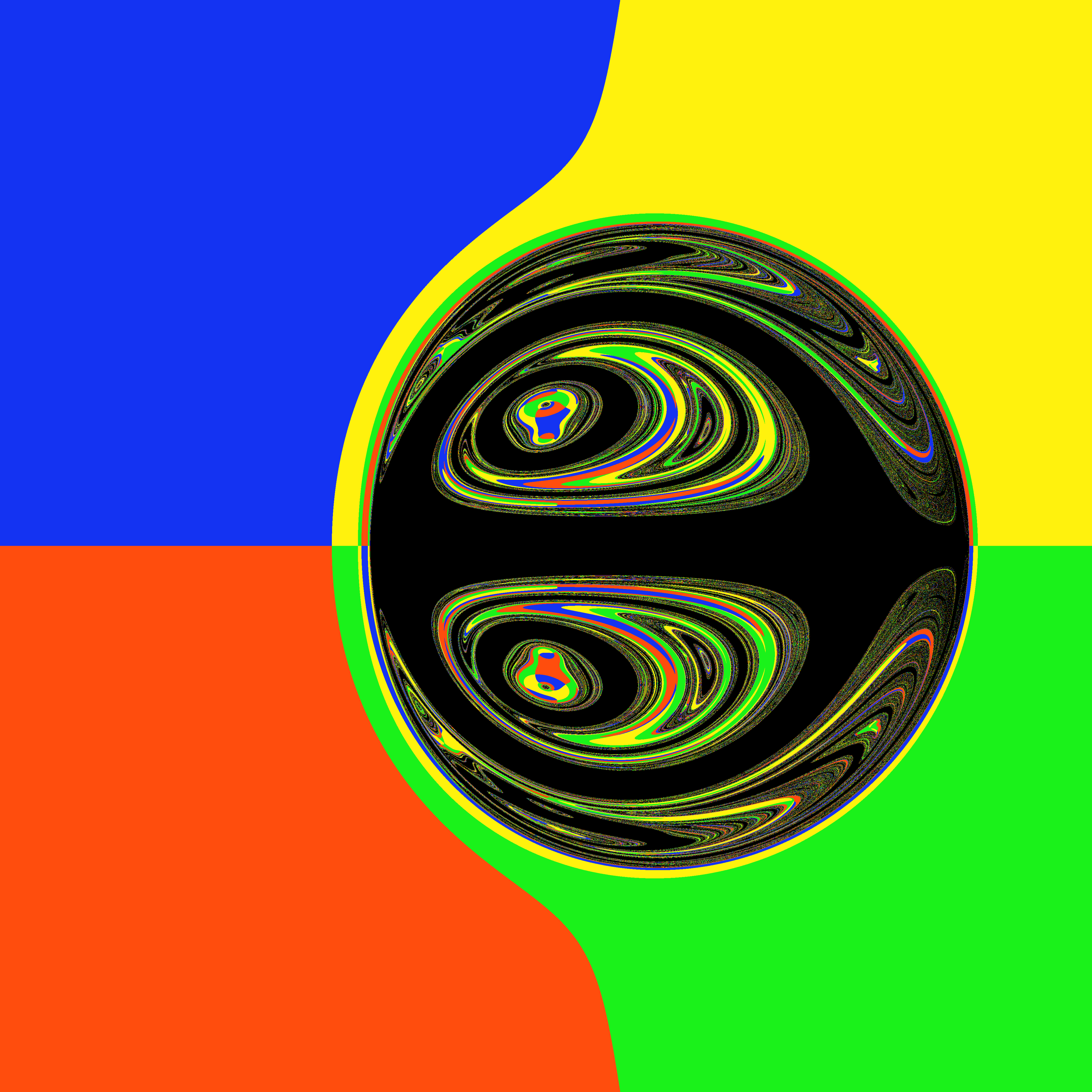}
        \caption{$\beta_2=116$}
        \label{fig:betaevolution_1}
    \end{subfigure}
    \hfill
 \begin{subfigure}[b]{0.3\textwidth}
        \centering
        \includegraphics[width=\linewidth]{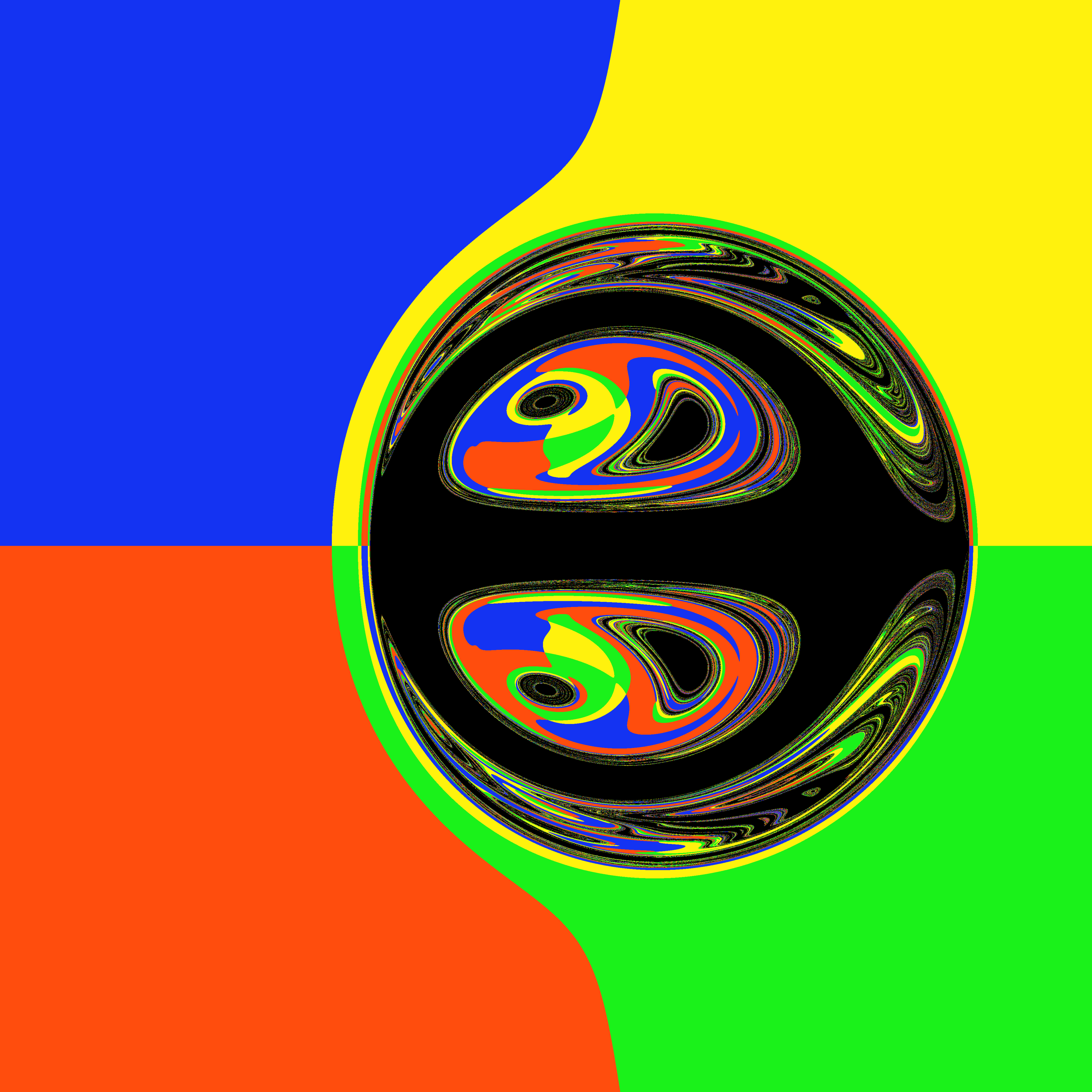}
        \caption{$\beta_2=14.5$}
        \label{fig:betaevolution_4}
    \end{subfigure}
    \hfill
\begin{subfigure}[b]{0.3\textwidth}
        \centering
        \includegraphics[width=\linewidth]{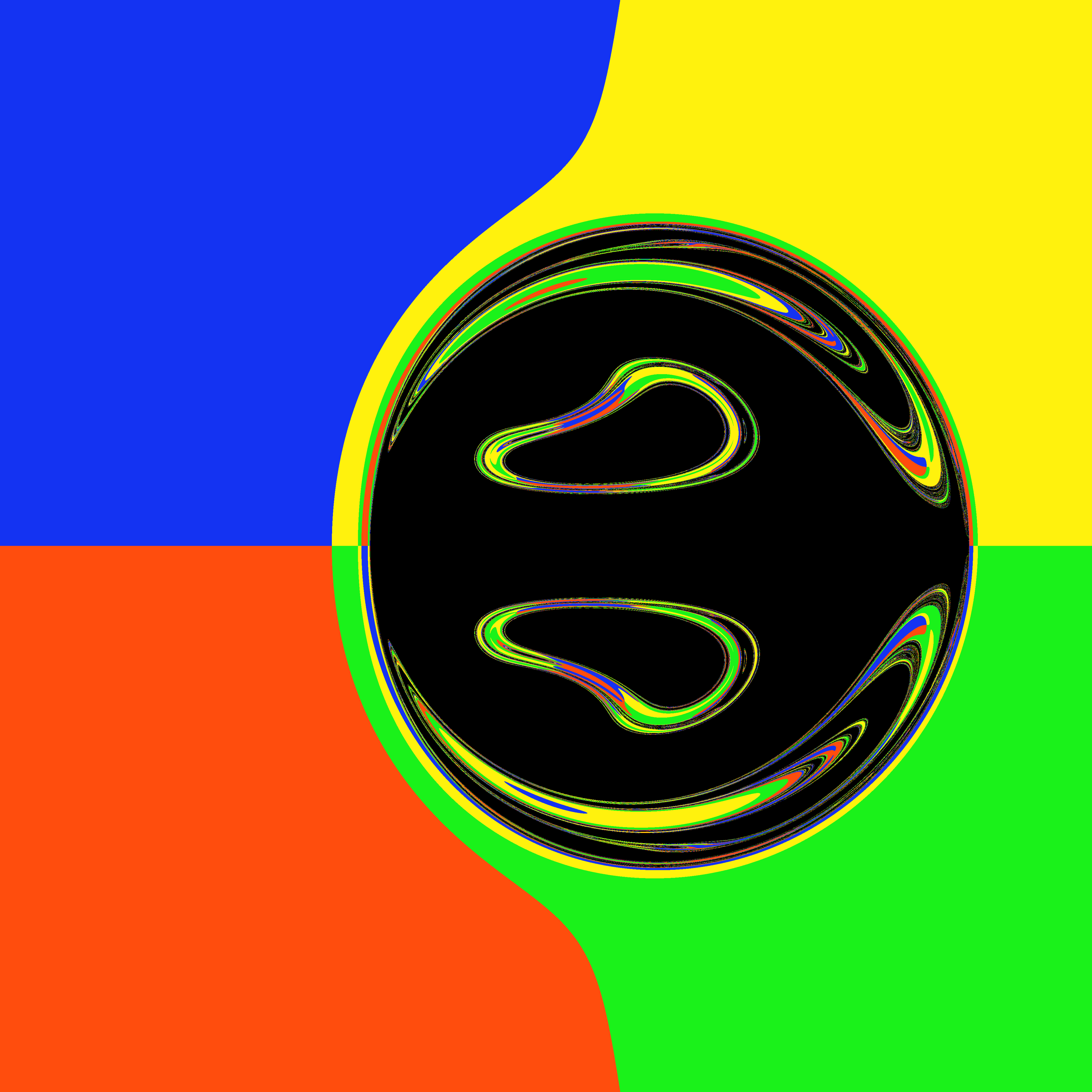}
        \caption{$\beta_2=3$}
        \label{fig:betaevolution_9}
    \end{subfigure}
    
     \medskip

     \begin{subfigure}[b]{0.3\textwidth}
        \centering
        \includegraphics[width=\linewidth]{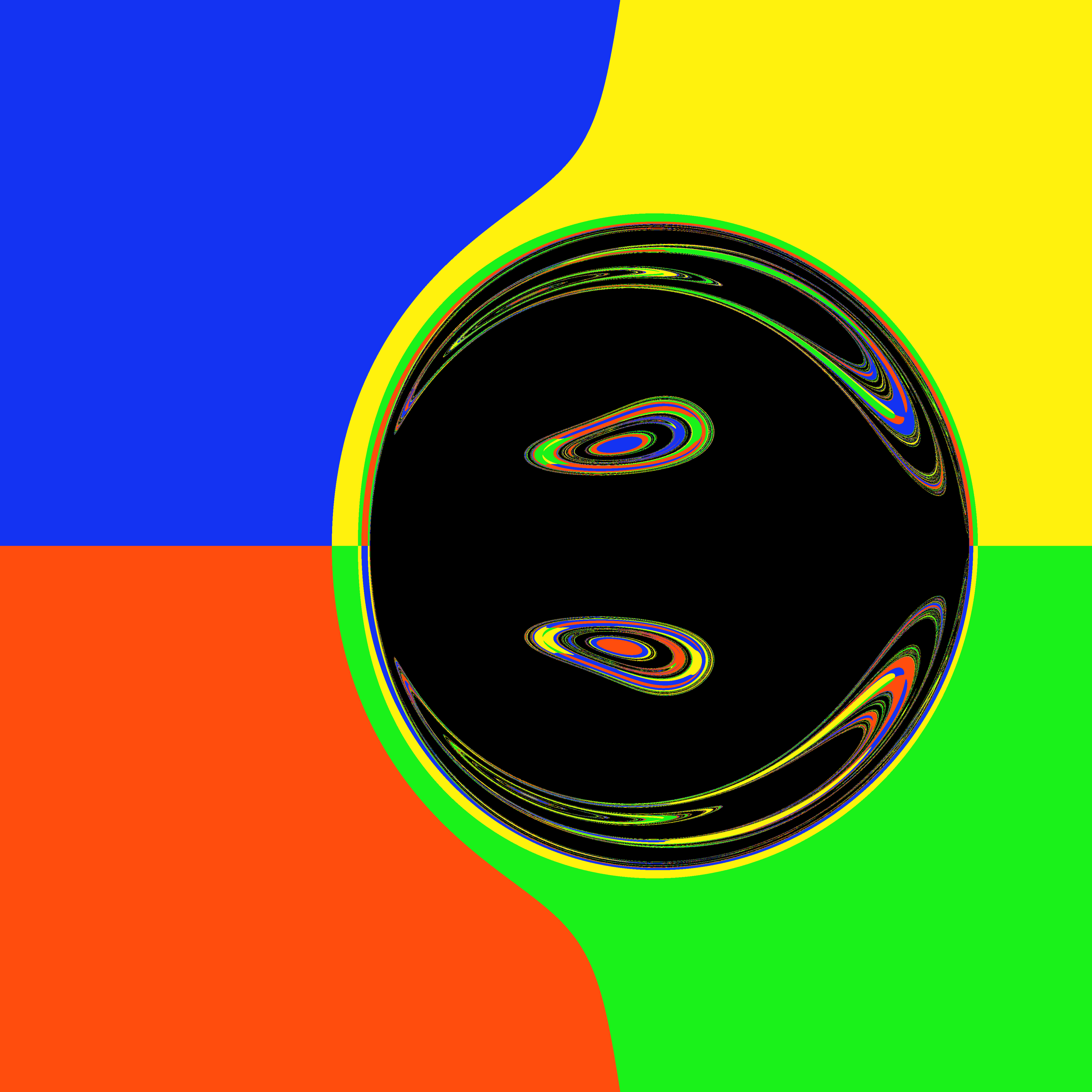}
        \caption{$\beta_2=1.8$}
        \label{fig:betaevolution_1}
    \end{subfigure}
    \hfill
 \begin{subfigure}[b]{0.3\textwidth}
        \centering
        \includegraphics[width=\linewidth]{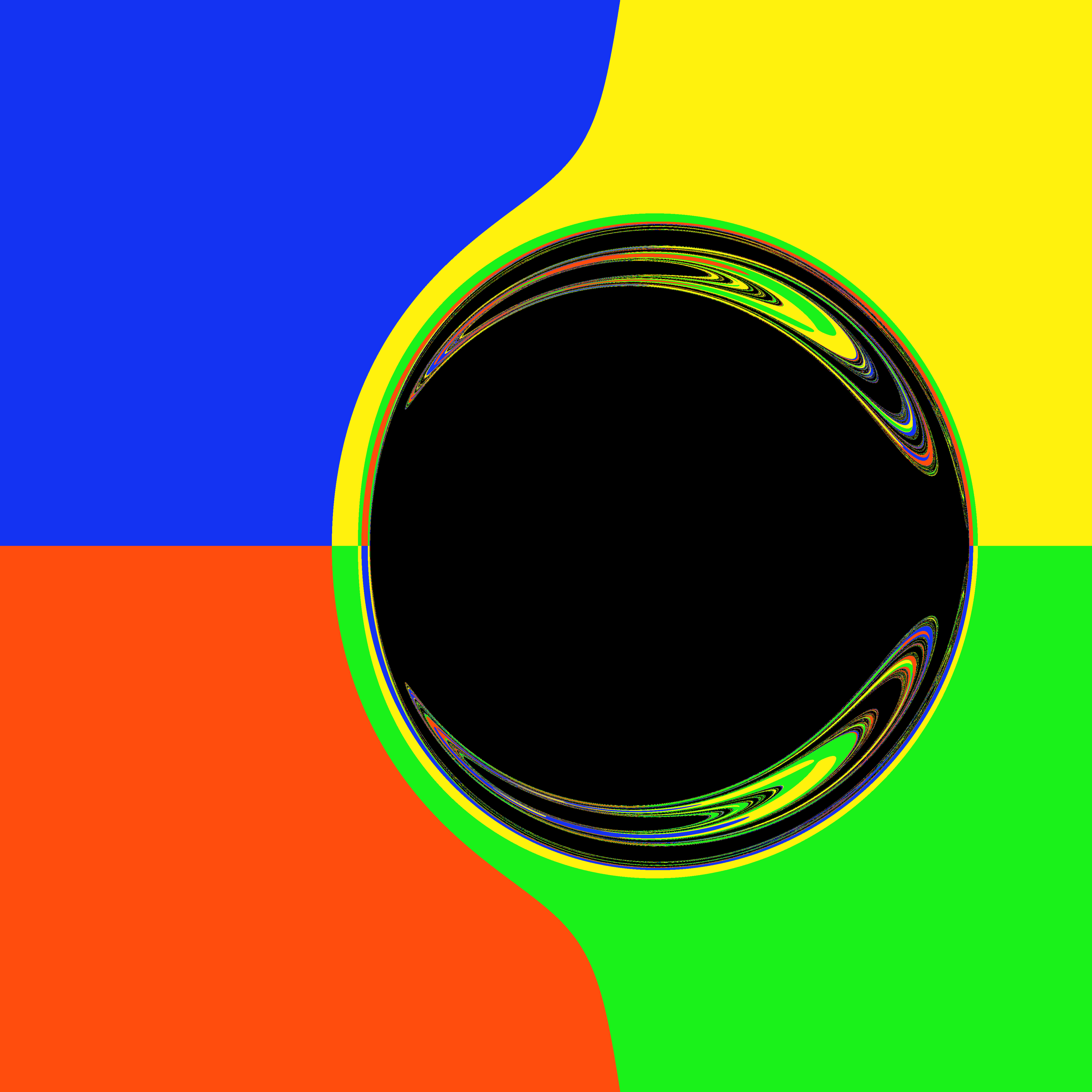}
        \caption{$\beta_2=1.08$}
        \label{fig:betaevolution_4}
    \end{subfigure}
    \hfill
\begin{subfigure}[b]{0.3\textwidth}
        \centering
        \includegraphics[width=\linewidth]{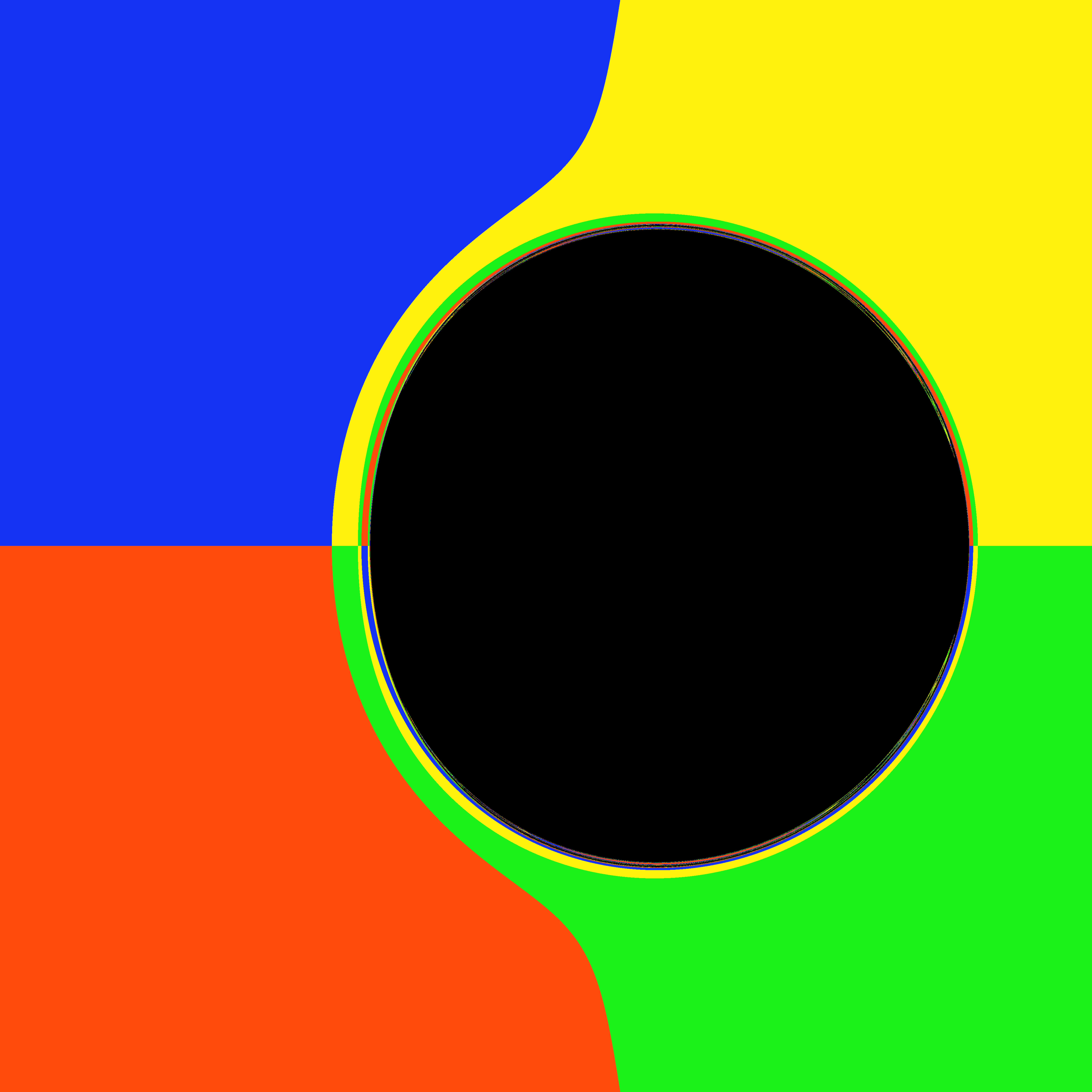}
        \caption{$\beta_2=0.08$}
        \label{fig:betaevolution_9}
    \end{subfigure}
    \caption{\footnotesize Shadows produced by the rotating wormhole with parameters $\bar{a}=0.9$, $\lambda=10^{-5}$ and for different values of the parameter $\beta_2$, as seen by an observer located at a radial coordinate $r_o\approx 100M_0$ in the equatorial plane $\theta=\frac{\pi}{2}$.}
    \label{fig:betaevolution}
\end{figure}

Figure \ref{fig:betaevolution} shows how the internal structure of the shadow of the deformed Kerr-like wormhole changes as the parameter $\beta_2$ decreases. For $\beta_2>1$, we observe a rich internal structure, with numerous regular and chaotic regions. However, as this parameter decreases, the shadow gradually loses its complex internal structure. At $\beta_2\approx 1$, two large colored regions disappear. As $\beta_2$ decreases further, the remaining bright regions closer to the boundary of the shadow gradually shrink.  In the limit $\beta_2\to 0$  the shadow is expected to become completely dark.

\vspace{0.2 cm}


\section{Chaotic geodesic motion: Poincaré sections}

In this section we present further evidence for the chaotic geodesic motion present in the system.
The Hamiltonian of the system, expressed in terms of the compact coordinates $(x,y)$ and their conjugate momenta $(p_x,p_y)$, evolves on the three-dimensional hypersurface $H(x,y,p_x,p_y)=0$ in the four-dimensional phase space. The Hamiltonian takes the form
\begin{equation}
    \begin{aligned}
        2H(x, y, p_x, p_y)=
        &\dfrac{\left(1-x^2\right)^2}{2\gamma(x)}(1-\bar{a}^2(1-x^2)^2)p^2_x+(1-y^2)p^2_y+ V_{\text{eff}}(x,y) \, , 
          \end{aligned}
\end{equation}
where $V_{\text{eff}}(x,y)$ is the potential (\ref{28}). 

In order to  analyze the evolution of a dynamical system, especially in the case of two degrees of freedom, it is convenient to use Poincaré sections \cite{Arnold:1989, Lichtenberg:1992, Wiggins:2003}. This method reduces the description of the dynamics on a hypersurface to the study of its intersections with a surface of fixed coordinate, which serves as an effective two-dimensional phase space. In  this work, we consider the Poincaré section $y=0$ (equatorial plane $\theta=\pi/2$)
described by the coordinates $(x, p_x)$, which corresponds to the equatorial plane. We record only those intersections of the evolving trajectory with the section for which $p_y>0$. Several classes of trajectories can be distinguished on the Poincaré section:

\textit{(i)} A finite set of isolated  points arise from periodic trajectories. Since these correspond to closed trajectories on invariant tori, they intersect the Poincaré section only at a finite number of points.

\textit{(ii)} Closed regular curves correspond to quasi-periodic trajectories. On an invariant torus, such trajectories are non-closed and densely fill the torus. Their intersection with the Poincaré section therefore forms a closed curve. 

\textit{(iii)} A two-dimensional region densely filled by intersections of a trajectory with the section can also appear. Such regions correspond to geodesics exhibiting chaotic behavior. In this case, the motion is no longer confined to a single invariant torus and instead explores a finite chaotic region of the constant-Hamiltonian hypersurface, whose intersection with the Poincaré section has nonzero area. 

 \begin{figure}[h!]
    \centering

        \includegraphics[width=0.62\linewidth]{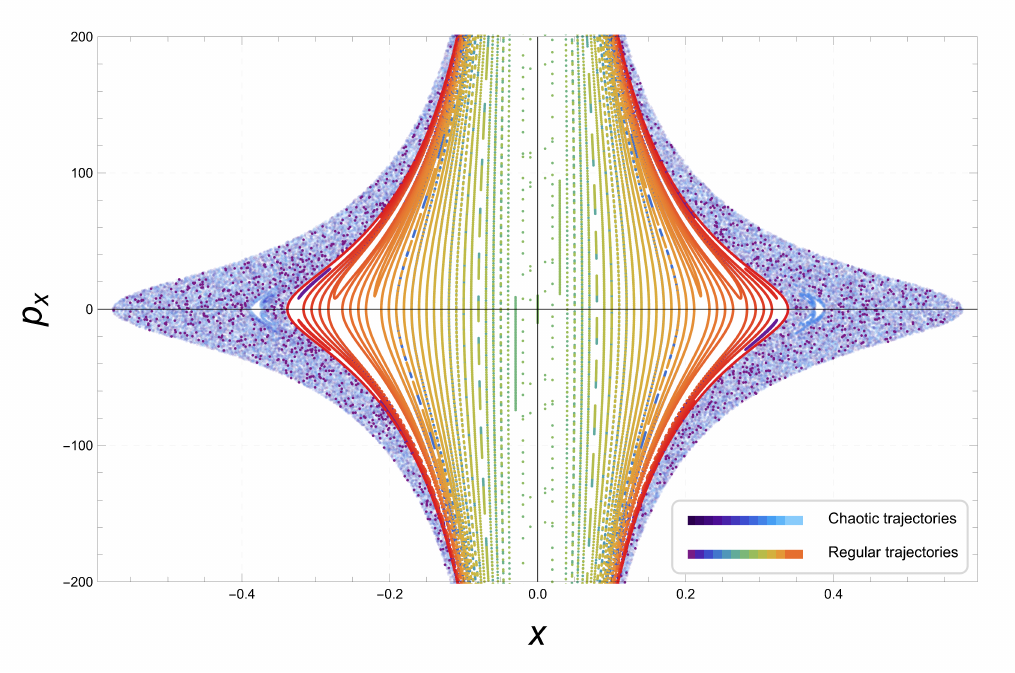}
        \hfill
        \includegraphics[width=0.35\linewidth]{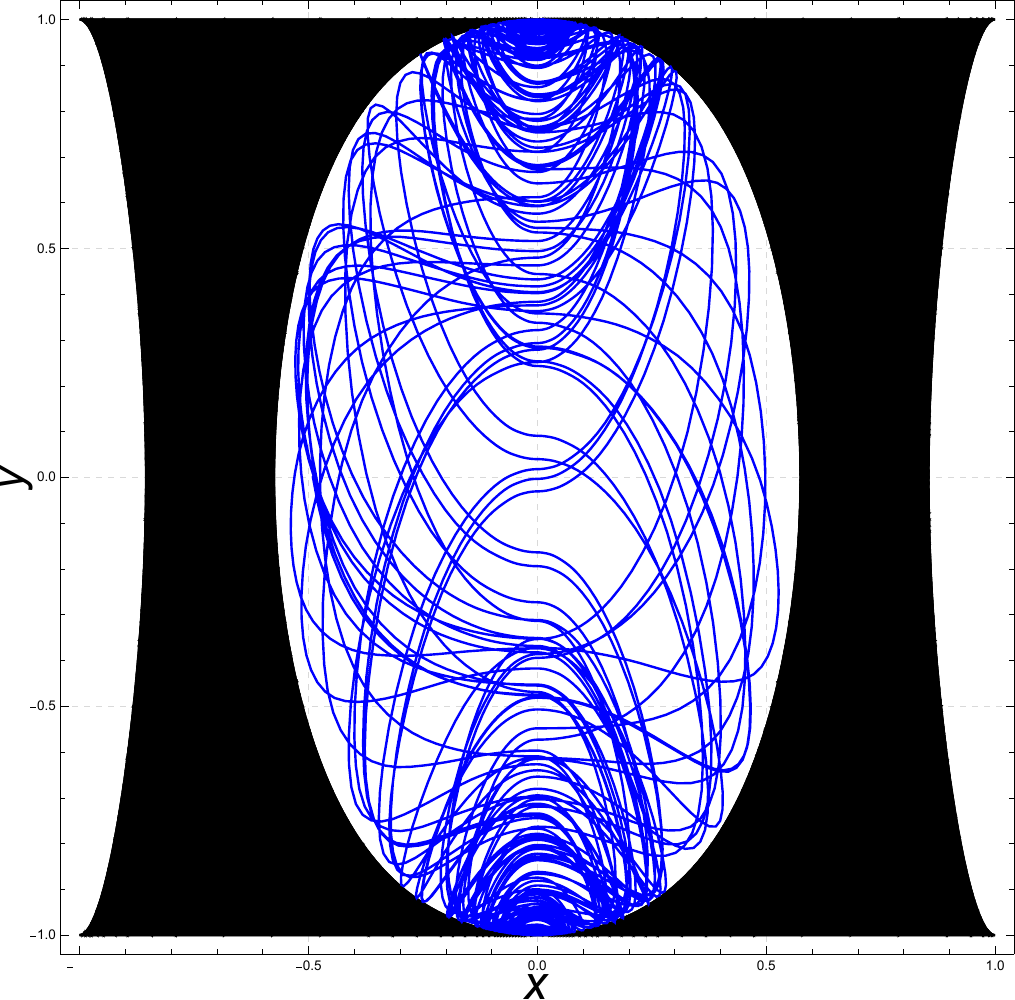}
        \caption{\footnotesize Left: Poincaré section with the following parameters $\lambda=10^{-5}$, $\lambda^2\beta_2=10^{-5}$, $\bar{a}=0.9$, $\bar{L}_z=-9$, $p_{x,0}=10$, $y_0=0$. Chaotic trajectories correspond to $0.34\leq |x_0| \leq 0.55$, whereas regular trajectories correspond to $|x_0|< 0.34$. Right:  example of a chaotic geodesic with the same parameters and $x_0=-0.49$.}
        \label{fig:poincaresection_a}
\end{figure}

\begin{figure}[h!]
        \centering
        \includegraphics[width=0.62\linewidth]{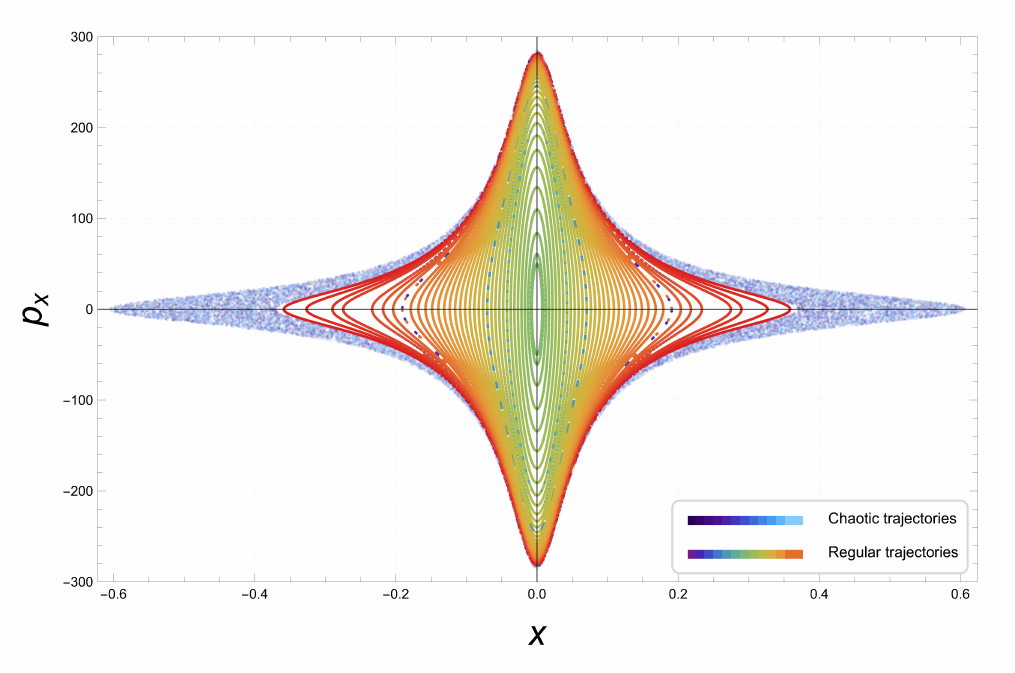}
        \hfill
        \includegraphics[width=0.35\linewidth]{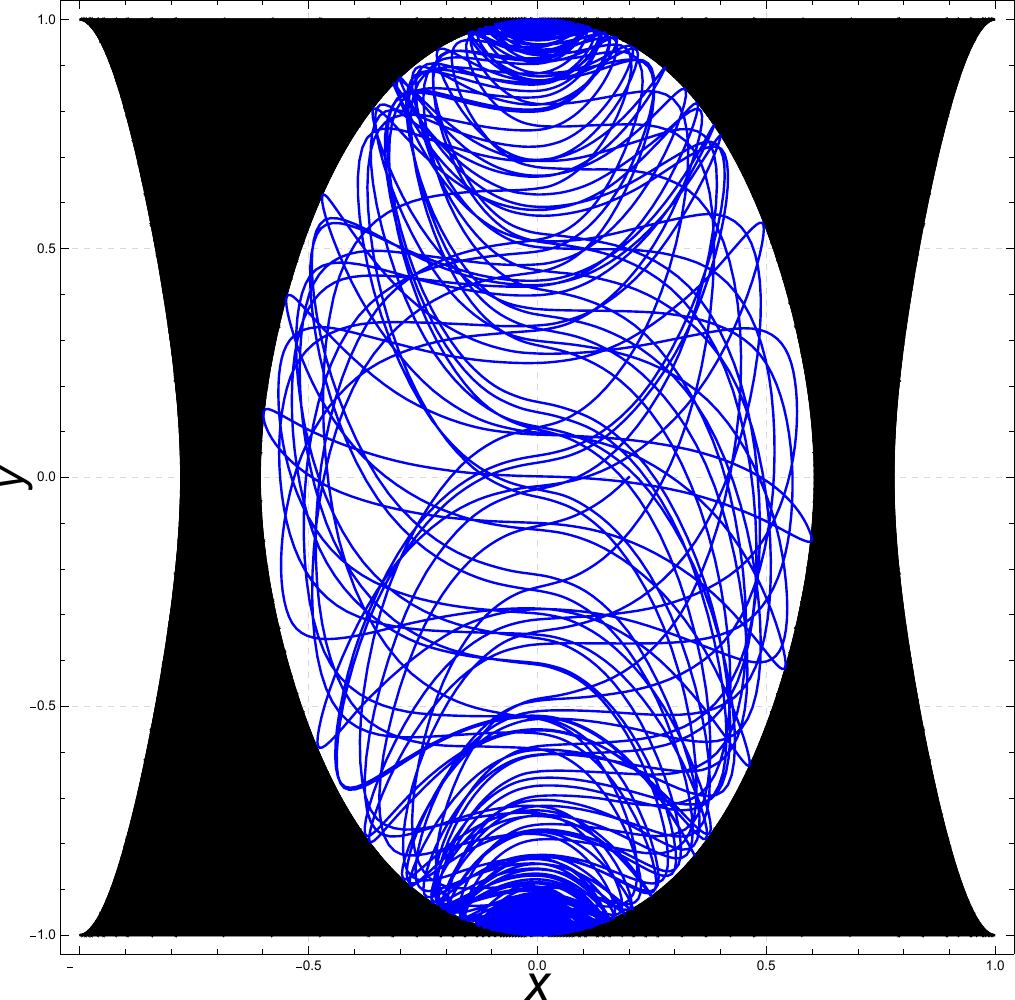}
        \caption{\footnotesize Left: Poincaré section with the following parameters $\lambda=10^{-5}$, $\lambda^2\beta_2=10^{-2}$, $\bar{a}=0.7$, $\bar{L}_z=-7$, $p_{x,0}=-50$, $y_0=0$. Chaotic trajectories correspond to $0.185\leq |x_0| \leq 0.21$, whereas regular trajectories correspond to $|x_0|< 0.18$. Right: example of a chaotic geodesic with the same parameters and $x_0=0.2$.}
        \label{fig:poincaresection_b}
\end{figure}

We look at the bound geodesics that may exist inside a cavity of the allowed region  and belong to any of these  three types discussed above. Figures \ref{fig:poincaresection_a} and \ref{fig:poincaresection_b} show the  Poincaré sections for different bound geodesics for several sets of geometric parameters and initial conditions. Only geodesics starting from the equatorial plane are considered. Geodesics of type \textit{(ii)} are shown using the "Rainbow" gradient color scheme, whereas chaotic geodesics of type \textit{(iii)} are shown using the "DeepSeaColors" gradient color scheme. Geodesics of type \textit{(i)} are periodic and require a particular choice of the parameters and initial conditions and are therefore not shown explicitly. However, small regular islands associated with periodic orbits can be seen.
 The points on the Poincaré section  corresponding to different chaotic trajectories overlap, so these regions appear as mixtures of different colors. Chaotic behavior can already be observed for relatively small values of the parameters, for example $\lambda^2\beta_2=10^{-5}$. For the set of initial conditions considered here, we observe that trajectories starting close to the boundary of the allowed region are among the first to exhibit chaotic behavior.

The Poincaré sections presented in Figure \ref{fig:poincaresection_a} and  Figure \ref{fig:poincaresection_b}  reveal the coexistence of regular and chaotic null geodesics within the allowed regions of the deformed Kerr-like wormhole. Regular trajectories generate smooth invariant curves, whereas chaotic trajectories populate extended regions of the section. These results demonstrate that the non-separable deformation can give rise to chaotic bound geodesic motion, even for relatively small values of the deformation parameters. The emergence of such dynamics provides additional insight into the complex behavior of null geodesics in the wormhole geometry. The signatures of the presence of chaotic motion are seen in the pictures of shadows presented above.

\section{Conclusions}

We have examined the role of metric deformations that break the separability of geodesic motion in two particular cases: the Kerr black hole and its Kerr-like wormhole mimicker. Our aim was to identify the potentially observable signatures of such deformations in the shadows of these compact objects.
In the case of the deformed Kerr black hole, the metric deformations lead to a slight distortion of the shadow boundary while leaving its dark interior intact. For the deformed Kerr-like wormhole, the situation is radically different. Luminous structures in the form of nested rings emerge within the otherwise dark interior of the shadow. These structures originate from null geodesics that propagate through the throat, reach a turning point, and subsequently return to our universe. Signatures of chaotic geodesic motion are also visible within the shadow. The existence of chaotic trajectories is demonstrated by analyzing the corresponding Poincaré sections. We also investigate the time evolution of the shadow, revealing the gradual emergence of these luminous structures.

Our findings suggest that the internal structure of the shadow, rather than merely the shape of its boundary, may provide a powerful diagnostic of the nature of compact objects. In particular, the emergence of luminous structures within an otherwise dark shadow could serve as a litmus test for distinguishing Kerr-like wormholes from genuine Kerr black holes. These results open up new perspectives for probing the horizonless nature of compact objects through optical observations.

\bigskip
\section*{Acknowledgments}  We thank M. Volkov for discussions.

\newpage
\appendix
\section{Analysis of the  Bertrand-Darboux conditions}
\label{app:nonseparability}
\setcounter{equation}0
\numberwithin{equation}{section}

By combining the first and second equations in (\ref{system}) and using the third condition, we obtain the following expression, which is convenient for further analysis
\be
 3P_{\theta}(\rho,\theta) T_\theta(\rho, \theta)+P(\rho,\theta)T_{\theta\theta}(\rho,\theta)
+2a^2P(\rho,\theta)\dfrac{\left(\partial_{\rho}A(\rho)\right)^2}{Q(\rho,\theta)}=0\, ,
    \label{eq}
\ee 
where we introduced 
\be
&&    T(\rho, \theta)=a^4S(\theta)+A^2(\rho)S^{-1}(\theta), \quad
    P(\rho,\theta)=-K_{\rho\theta}=\alpha\rho\theta+\beta\rho+\delta\theta+\epsilon, \nonumber \\
 && S(\theta)=\sin^2\theta,\quad A(\rho)=r^2(\rho)+a^2.
\ee
Using the fact that $\partial_{\rho}A(\rho)=2r(\rho)\sqrt{\Delta(\rho)}$ we can rewrite this equation in the following form 
\begin{equation}
    P\left[\dfrac{8a^2r^2\Delta(\rho)}{Q(\rho,\theta)}+T_{\theta\theta}\right]+3P_{\theta}T_{\theta}=0.
\lb{A}
\end{equation}


\noindent Let us now consider this expression in the equatorial plane.  The following relations hold,
\begin{equation}
    S_{\theta}\left(\dfrac{\pi}{2}\right)=0,\quad S_{\theta\theta}\left(\dfrac{\pi}{2}\right)=-2,\quad\left(S^{-1}\left(\dfrac{\pi}{2}\right)\right)_{\theta}=0,\quad\left(S^{-1}\left(\dfrac{\pi}{2}\right)\right)_{\theta\theta}=2.
\end{equation}
Equation (\ref{A}) on the equatorial plane then reduces to the following form,
\begin{equation}
    P\left(\rho,\frac{\pi}{2}\right)\left[\dfrac{8a^2r^2\Delta(\rho)}{Q(\rho,\frac{\pi}{2})}+2r^4+4a^2r^2\right]=0.
\end{equation}
We consider the region in which both $\Delta(\rho)$ and $Q(\rho, \theta)$ are positive.
Then since the expression in brackets is strictly positive, we conclude that $P(\rho, \frac{\pi}{2})=0$ everywhere in the equatorial plane. 
Note that this equality must hold for any $\rho$, which implies that, 
\begin{equation}
    \alpha\dfrac{\pi}{2}+\beta=\delta\dfrac{\pi}{2}+\epsilon=0.
    \lb{alpha}
\end{equation}
Next, we differentiate the original equation \eqref{eq} with respect to $\theta$ and again evaluate it in the equatorial plane. Taking into account the conditions obtained above, we find that
\begin{equation}
    P_{\theta}\left(\rho,\frac{\pi}{2}\right)\left[\dfrac{8a^2r^2\Delta(\rho)}{Q(\rho, \frac{\pi}{2})}+8r^4+16a^2r^2\right]=0.
\end{equation}
Since the expression in brackets is strictly positive, the following condition $P_{\theta}(\rho,\frac{\pi}{2})=0$ must hold everywhere in the equatorial plane. 
This condition  leads to $\alpha=\delta=0$. Together with (\ref{alpha}) this 
 implies that all the coefficients $\alpha, \beta, \delta, \epsilon$ must vanish.  Thus, the off-diagonal component of the Killing tensor, $K_{\rho \theta}=0$, vanishes for all values of $\rho$ and $\theta$.


\section{Wormhole throat as a minimal surface}
\setcounter{equation}0
\numberwithin{equation}{section}
At constant time the metric (\ref{1}) induces the spatial metric 
\be
ds^2=\Sigma(\text{d}\rho^2+\text{d}\theta^2)+\frac{B(\rho,\theta)\sin^2\theta}{\Sigma}\text{d}\phi^2\, ,
\lb{B1}
\ee
where we use the coordinate $\rho$ defined in (\ref{rho})  so that $r'_\rho=\sqrt{\Delta(r)}$, $\Sigma=r^2+a^2\cos^2\theta$  and we define
\be
B(r,\theta)=(r^2+a^2)^2-a^2Q(r,\theta)\sin^2\theta\, ,
\lb{B2}
\ee
where 
\be
Q=r^2-2rM(r,\theta)+a^2\, , \  \ M(r,\theta)=\frac{M_0}{1+\lambda^2}(1-h(r,\theta))\, .
\ee

Suppose that the 2-surface is given by the equation
\be
\rho=\rho(\theta, \phi)\, .
\lb{B3}
\ee
Then the metric induced on the 2-surface has components
\be
q_{\theta,\theta}=\Sigma(1+\rho_{,\theta}^2)\, , \  \  q_{\theta,\phi}=\Sigma \rho_{,\theta}\rho_{,\phi}\, , \  \  q_{\phi,\phi}=\frac{B(\rho,\theta)\sin^2\theta}{\Sigma}+
\Sigma \rho_{,\phi}^2\, .
\lb{B4}
\ee
Its determinant is
\be
{\rm det}\,  q=B\sin^2\theta (1+\rho_{,\theta}^2)+\Sigma^2 \rho_{,\phi}^2\, .
\lb{B5}
\ee
The area of the 2-surface is
\be
A[\rho(\theta, \phi)]=\int \int \text{d}\theta \text{d}\phi\sqrt{B\sin^2\theta (1+\rho_{,\theta}^2)+\Sigma^2 \rho_{,\phi}^2}
\, .
\lb{B6}
\ee
The $Z_2$ symmetry of the metric (\ref{1}) suggests that the candidate for the minimal surface is $\rho(\theta,\phi)=0$. In order to check this, we compute the linear variation of the area,
\be
\delta A =\frac{1}{2}\int \int \text{d}\theta \text{d}\phi\sin\theta \, \frac{B'_r}{\sqrt{B}}\sqrt{\Delta(r)}\, \delta \rho(\theta,\phi)
\, .
\lb{B7}
\ee
This variation vanishes, provided $\Delta(r)=0$ so that $r=r_+$. This indeed corresponds to $\rho=0$ as we anticipated. In order to guarantee  that there is no other minimal surface for $r>r_+$ it is sufficient to impose the condition that $B'_r>0$ for $r>r_+$.  The calculation gives
\be
B'_r=2r\left[2r^2+a^2\left(1+\cos^2\theta\right)\right] +\frac{2M_0a^2}{1+\lambda^2}\sin^2\theta \left(1-h(r,\theta)-rh'_r(r,\theta)\right)
\, .
\lb{B8}
\ee
In order to have $B'_r>0$  it is sufficient to impose the following condition on the deformation function $h(r,\theta)$ that
\be
1-h(r,\theta)-rh'_r(r,\theta)\geq 0
\, .
\lb{B9}
\ee

In order to make sure that the 2-surface $\rho=0$ is indeed minimal we compute the second variation of the area
\be
\delta^2 A =\frac{1}{2}\int \int \text{d}\theta \text{d}\phi\sin\theta \left(\sqrt{B_+}\delta\rho_{,\theta}^2+ \frac{\Sigma_+^2}{\sqrt{B_+}\sin^2\theta}\delta\rho_{,\phi}^2+
\frac{B''_{\rho\rho +}}{2\sqrt{B_+}} \delta \rho^2\right)
\, ,
\lb{B10}
\ee
where $\Sigma_+=r_+^2+a^2\cos^2\theta$, $B_+=B(r_+,\theta)$. For positivity of the second variation, $\delta^2 A>0$,
it is sufficient to impose the condition that $B''_{\rho\rho +}=B''_{\rho\rho }(r_+,\theta)\geq 0$. The computation shows that
\be
B''_{\rho\rho +}=\frac{(r_+-r_-)}{2}B'_r(r_+)\, .
\lb{B11}
\ee
It is non-negative provided that the condition (\ref{B9}) is extended to $r=r_+$. 

Condition (\ref{B9})  is not too restrictive. It allows for any power-law decay. Indeed, assuming that $h(r,\theta)=\beta a^n/r^n$ the condition (\ref{B9})
is satisfied for any $n\geq 1$, provided $\beta$ is positive. In particular this condition holds for our choice (\ref{24}) for which $n=2$.

\section{Ray-tracing algorithm}
\setcounter{equation}0
\numberwithin{equation}{section}
\label{app:raytracing}

In this appendix, we describe the algorithm used to construct the shadows. For this purpose, we use the ray-tracing algorithm, which was described in the main text and used to calculate the shadow parameters in the separable case. Let us briefly recall the main idea. The algorithm is based on tracing light rays backward from the observer. Since the metric is invariant under the simultaneous transformations $t\to -t$ and $\phi\to -\phi$, the backward trajectories can be related to forward-propagating geodesics. 

We consider an observer located at some point $(r_o, \theta_o, \phi_o)$. A null geodesic is ``emitted" from the observer's eye and propagates backward in time. This geodesic can have the following possible behaviors:

\textit{(i)} The geodesic can be scattered by the object under consideration and, by the end of the observation time, return to the same universe where the observer is located and reach infinity (or at least some spherical surface located beyond the observer, on which light sources are assumed to be distributed).

\textit{(ii)} The geodesic can be captured by the object and never reach infinity. By a captured geodesic, we mean a geodesic that either escapes to infinity in the other universe (or crosses the horizon, as in the case of a black hole) or does not reach infinity before the end of the observation time. In the case of a black hole, the latter type includes geodesics with impact parameters corresponding to unstable photon orbits. 

When constructing the image seen by the observer, we assume that the origin of the image coordinates is located at the center of the observer's screen. Therefore, the radial direction corresponds to the center of the image. To construct the image, we need to consider different rays emitted from the observer's eye at different angles relative to the radial direction. Therefore, the components $p_{\theta}$ and $p_{\phi}=L_z$ of the geodesic momentum, calculated in the observer's local orthonormal frame, determine the entire image. Thus, each pixel in the image corresponds to a pair of initial conditions that completely determine a null geodesic emitted from the observer's eye. 

The pixels corresponding to geodesics of the first type in the classification above are assigned colors according to the quadrant in which the geodesic arrives. The pixels corresponding to geodesics of the second type are colored black. In the backward-tracing picture, geodesics of the first type originate somewhere in the observer's universe, starting from the sphere of light sources. After evolving under the influence of the compact  object under consideration, they reach the observer's eye and are detected. Geodesics of the second type, when traced backward in time, must originate from a region that is not accessible to the external observer: either behind the horizon or in the other universe (we assume that light comes only from the universe in which the observer is located). 

Let us now describe the relation between the pixel coordinates in the image and the initial conditions of the geodesics. For convenience, we consider a Zero Angular Momentum Observer (ZAMO), i.e., an observer with zero angular momentum $p^{\text{ZAMO}}_{\phi}=0$. Due to the frame-dragging effect, such an observer rotates with angular velocity
\begin{equation}
    \omega_{\text{ZAMO}}=-\dfrac{g_{t\phi}}{g_{\phi\phi}}.
\end{equation}
We can then introduce a convenient local orthonormal tetrad for the ZAMO as follows:
\begin{equation}
    \begin{aligned}
        &e_{\hat{t}}=\sqrt{\dfrac{\Sigma\left(r^2+a^2\right)+2a^2M(r,\theta)r\sin^2\theta}{\Sigma Q(r,\theta)}}\left[\partial_t+\omega_{\text{ZAMO}}\partial_{\phi}\right]
        \\[5pt]
        &e_{\hat{r}}=\sqrt{\dfrac{\Delta(r)}{\Sigma}}\partial_r
        \\[5pt]
        &e_{\hat{\theta}}=\dfrac{1}{\sqrt{\Sigma}}\partial_{\theta}
        \\[5pt]
        &e_{\hat{\phi}}=\sqrt{\dfrac{\Sigma}{\Sigma\left(r^2+a^2\right)+2a^2M(r,\theta)r\sin^2\theta}}\dfrac{\partial_{\phi}}{\sin\theta}
    \end{aligned}.
    \label{tetradeZAMO}
\end{equation}
Let the observer's screen be described by the coordinates $(X,Y)$. Then the direction of a ray in the local tetrad is given by the following vector:
\begin{equation}
    \Vec{n}=\dfrac{1}{\sqrt{1+X^2+Y^2}}\left(-1,~Y,~-X\right).
\end{equation}
The minus sign in $n^{\hat{r}}$ is chosen so that the ray is directed towards the object. The local momentum of the photon then takes the following form
\begin{equation}
    k^{\mu}=e^{\mu}_{\hat{t}}+n^{\hat{i}}e^{\mu}_{\hat{i}}.
\end{equation}
On the other hand, the azimuthal component in the local orthonormal tetrad has the following form, assuming that the observer is located far from the object:
\begin{equation}
    p^{\hat{\phi}}=p_{\hat{\phi}}=e^{\mu}_{\hat{\phi}}p_{\mu}\approx\dfrac{L_z}{r_o\sin\theta_o}.
\end{equation}
Therefore, we obtain the following relation between the coordinate $X$ and the azimuthal angular momentum $L_z$ of the geodesic:
\begin{equation}
    L_z\approx -r_o\sin\theta_o\dfrac{X}{\sqrt{1+X^2+Y^2}}.
\end{equation}
Recall that the image shows geodesics emitted from the observer, while real light rays must propagate in the opposite time direction. At the same time, we must also apply the transformation $\phi\to -\phi$. Therefore, the coordinate $X$ has the same sign as the azimuthal angular momentum of a forward-propagating geodesic. 

The momentum along the polar direction in the local ZAMO frame is given by 
\begin{equation}
    p^{\hat{\theta}}=p_{\hat{\theta}}\approx\dfrac{p_{\theta}}{r_o}.
\end{equation}
Therefore, we obtain the following relation between the coordinate $Y$ and the polar momentum of the geodesic:
\begin{equation}
    p_{\theta}=r_o\dfrac{Y}{\sqrt{1+X^2+Y^2}}.
\end{equation}
We also note that there is a simple relation between the standard Bardeen coordinates $(\alpha,~\beta)$ \cite{Bardeen:1973tla} used to study the shadow boundaries of rotating objects and the coordinates $(X,~Y)$ on the observer's screen:
\begin{equation}
    \alpha\approx r_o\dfrac{X}{\sqrt{1+X^2+Y^2}},\quad \beta\approx r_o\dfrac{Y}{\sqrt{1+X^2+Y^2}}.
\end{equation}




\newpage


\begin{thebibliography}{999}

\bibitem{Genzel:2024vou}
R.~Genzel, F.~Eisenhauer and S.~Gillessen,
``Experimental studies of black holes: status and future prospects,''
Astron. Astrophys. Rev. \textbf{32} (2024) no.1, 3
\href{https://arxiv.org/abs/2404.03522}{[arXiv:2404.03522 [astro-ph.GA]]}.

\bibitem{Damour:2007ap}
T.~Damour and S.~N.~Solodukhin,
``Wormholes as black hole foils,''
Phys. Rev. D \textbf{76} (2007), 024016
\href{https://arxiv.org/abs/0704.2667}{[arXiv:0704.2667 [gr-qc]]}.

\bibitem{Solodukhin:2025opw}
S.~N.~Solodukhin and V.~Tagiev,
``Exploring the landscape of black hole mimickers,''
Phys. Rev. D \textbf{113} (2026) no.6, 064017
\href{https://arxiv.org/abs/2511.03879}{[arXiv:2511.03879 [gr-qc]]}.

\bibitem{Cardoso:2016rao}
V.~Cardoso, E.~Franzin and P.~Pani,
``Is the gravitational-wave ringdown a probe of the event horizon?,''
Phys. Rev. Lett. \textbf{116} (2016) no.17, 171101
[erratum: Phys. Rev. Lett. \textbf{117} (2016) no.8, 089902]
\href{https://arxiv.org/abs/1602.07309}{[arXiv:1602.07309 [gr-qc]]}.

\bibitem{Bueno:2017hyj}
P.~Bueno, P.~A.~Cano, F.~Goelen, T.~Hertog and B.~Vercnocke,
``Echoes of Kerr-like wormholes,''
Phys. Rev. D \textbf{97} (2018) no.2, 024040
\href{https://arxiv.org/abs/1711.00391}{[arXiv:1711.00391 [gr-qc]]}.

\bibitem{Teo:1998dp}
E.~Teo,
``Rotating traversable wormholes,''
Phys. Rev. D \textbf{58} (1998), 024014
\href{https://arxiv.org/abs/gr-qc/9803098}{[arXiv:gr-qc/9803098 [gr-qc]]}.

\bibitem{Clement:2022pjr}
G.~Cl{\'e}ment and D.~Gal'tsov,
``Rotating traversable wormholes in Einstein-Maxwell theory,''
Phys. Lett. B \textbf{838} (2023), 137677
\href{https://arxiv.org/abs/2210.08913}{[arXiv:2210.08913 [gr-qc]]}.

\bibitem{Volkov:2026rpu}
M.~S.~Volkov,
``Stationary generalizations for the vacuum ring wormhole,''
Phys. Rev. D \textbf{114} (2026) no.8, 084031
\href{https://arxiv.org/abs/2605.27600}{[arXiv:2605.27600 [gr-qc]]}.

\bibitem{Cunha:2015yba}
P.~V.~P.~Cunha, C.~A.~R.~Herdeiro, E.~Radu and H.~F.~Runarsson,
``Shadows of Kerr black holes with scalar hair,''
Phys. Rev. Lett. \textbf{115} (2015) no.21, 211102
\href{https://arxiv.org/abs/1509.00021}{[arXiv:1509.00021 [gr-qc]]}.

\bibitem{Heidmann:2022ehn}
P.~Heidmann, I.~Bah and E.~Berti,
``Imaging topological solitons: The microstructure behind the shadow,''
Phys. Rev. D \textbf{107} (2023) no.8, 084042
\href{https://arxiv.org/abs/2212.06837}{[arXiv:2212.06837 [gr-qc]]}.

\bibitem{Gyulchev:2024iel}
G.~N.~Gyulchev, A.~Roy, L.~G.~Collodel, P.~G.~Nedkova, S.~S.~Yazadjiev and D.~D.~Doneva,
``Shadows of rotating hairy Kerr black holes coupled to time periodic scalar fields with a nonflat target space,''
Phys. Rev. D \textbf{109} (2024) no.10, 104051
\href{https://arxiv.org/abs/2402.08469}{[arXiv:2402.08469 [gr-qc]]}.

\bibitem{Benenti1997}
S. Benenti,
Intrinsic characterization of the variable separation
in the Hamilton--Jacobi equation,
\href{https://pubs.aip.org/aip/jmp/article-abstract/38/12/6578/460502/Intrinsic-characterization-of-the-variable?redirectedFrom=fulltext}{J. Math. Phys. \textbf{38}, 6578--6602 (1997)}.

\bibitem{Waterloo}
R.~G.~McLenaghan and R.~G.~Smirnov, ``Intrinsic Characterizations of Orthogonal
Separability for Natural Hamiltonians with Scalar
Potentials on Pseudo-Riemannian Spaces'', \href{https://link.springer.com/article/10.2991/jnmp.2002.9.s1.12}{Journal of Nonlinear Mathematical Physics,  Volume 9, Supplement 1 (2002), 140–151}.

\bibitem{Carter:1968rr}
B.~Carter,
``Global structure of the Kerr family of gravitational fields,''
\href{https://journals.aps.org/pr/abstract/10.1103/PhysRev.174.1559}{Phys. Rev. \textbf{174} (1968), 1559--1571}.

\bibitem{Cunha:2016bjh}
P.~V.~P.~Cunha, J.~Grover, C.~Herdeiro, E.~Radu, H.~Runarsson and A.~Wittig,
``Chaotic lensing around boson stars and Kerr black holes with scalar hair,''
Phys. Rev. D \textbf{94} (2016) no.10, 104023
\href{https://arxiv.org/abs/1609.01340}{[arXiv:1609.01340 [gr-qc]]}.

\bibitem{shadowformingvideo}
Time evolution of the shadow of the deformed Kerr-like wormhole: \href{https://youtu.be/xyuy7d0F-SI}{https://youtu.be/xyuy7d0F-SI}


\bibitem{Arnold:1989}
V.~I.~Arnold,
\href{https://doi.org/10.1007/978-1-4757-2063-1}
{\textit{Mathematical Methods of Classical Mechanics}, 2nd ed., Springer-Verlag, New York (1989)}.


\bibitem{Lichtenberg:1992}
A.~J.~Lichtenberg and M.~A.~Lieberman,
\href{https://doi.org/10.1007/978-1-4757-2184-3}
{\textit{Regular and Chaotic Dynamics}, 2nd ed., Springer-Verlag, New York (1992)}.


\bibitem{Wiggins:2003}
S.~Wiggins,
\href{https://doi.org/10.1007/b97481}
{\textit{Introduction to Applied Nonlinear Dynamical Systems and Chaos}, 2nd ed., Springer-Verlag, New York (2003)}.


\bibitem{Bardeen:1973tla}
J.~M.~Bardeen,
``Timelike and null geodesics in the Kerr metric,''
Proceedings, Ecole d'Et{\'e} de Physique Th{\'e}orique: Les Astres Occlus : Les Houches, France, August, 1972, 215--240 (1973)



\end{thebibliography}
\end{document}